%% file: main.tex
\documentclass[aps,prc,twocolumn,superscriptaddress,nofootinbib,floatfix]{revtex4-2}

\usepackage{amsmath,amssymb}
\usepackage{bm}
\usepackage{graphicx}
\usepackage{booktabs}        
\usepackage{multirow}
\usepackage{xcolor}
\usepackage{hyperref}
\hypersetup{colorlinks=true,linkcolor=blue!60!black,citecolor=blue!60!black,urlcolor=blue!60!black}
\usepackage[normalem]{ulem}

\usepackage{tikz}

\input{macros}

\graphicspath{{figures/}}

\begin{document}

\title{Higher partial waves and the tensor force in two-nucleon scattering
\\ at a heavy SU(3) flavor-symmetric point}

\author{John Meneghini}
\affiliation{Department of Physics, Carnegie Mellon University, Pittsburgh, Pennsylvania 15213, USA}

\author{Joseph Moscoso}
\email[]{jmoscoso@umd.edu}
\affiliation{Department of Physics, University of Maryland, College Park, MD 20742, USA}
\affiliation{Department of Physics and Astronomy, University of North Carolina, Chapel Hill, North Carolina 27516-3255, USA}
\affiliation{Nuclear Science Division, Lawrence Berkeley National Laboratory, Berkeley, California 94720, USA}

\author{John Bulava}
\affiliation{Fakult\"at f\"ur Physik und Astronomie, Institut f\"ur Theoretische Physik II, Ruhr-Universit\"at Bochum, 44780 Bochum, Germany}

\author{M.A.~Clark}
\affiliation{NVIDIA Corporation, Santa Clara, California 95051, USA}

\author{Andrew~Hanlon}
\affiliation{Center for Nuclear Research, Department of Physics, Kent State University, Kent, Ohio 44242, USA}

\author{Ben H\"orz}
\affiliation{Intel Deutschland GmbH, Dornacher Str. 1, 85622 Feldkirchen, Germany}

\author{Malcolm Lazarow}
\affiliation{Department of Physics, University of California, Berkeley, California 94720, USA}
\affiliation{Nuclear Science Division, Lawrence Berkeley National Laboratory, Berkeley, California 94720, USA}

\author{Colin Morningstar}
\affiliation{Department of Physics, Carnegie Mellon University, Pittsburgh, Pennsylvania 15213, USA}

\author{Amy~Nicholson}
\affiliation{Department of Physics and Astronomy, University of North Carolina, Chapel Hill, North Carolina 27516-3255, USA}
\affiliation{Nuclear Science Division, Lawrence Berkeley National Laboratory, Berkeley, California 94720, USA}

\author{Fernando~Romero-L\'opez}
\affiliation{Institute for Theoretical Physics, Albert Einstein Center for Fundamental Physics, \\ University of Bern, 3012 Bern, Switzerland}

\author{Pavlos Vranas}
\affiliation{Physics Division, Lawrence Livermore National Laboratory, Livermore, CA 94550, USA}
\affiliation{Nuclear Science Division, Lawrence Berkeley National Laboratory, Berkeley, California 94720, USA}

\author{Andr\'e Walker-Loud}
\affiliation{Nuclear Science Division, Lawrence Berkeley National Laboratory, Berkeley, California 94720, USA}
\affiliation{Department of Physics, University of California, Berkeley, California 94720, USA}
\affiliation{NERSC, Lawrence Berkeley National Laboratory, Berkeley, CA 94720, USA}

\collaboration{for the Baryon Scattering (BaSc) Collaboration}

\begin{tikzpicture}[remember picture,overlay,shift={(current page.north west)}]
  \node[anchor=north west,xshift=0cm,yshift=0cm]
  {\href{https://basc-collaboration.github.io/}{\includegraphics[width=1.8cm]{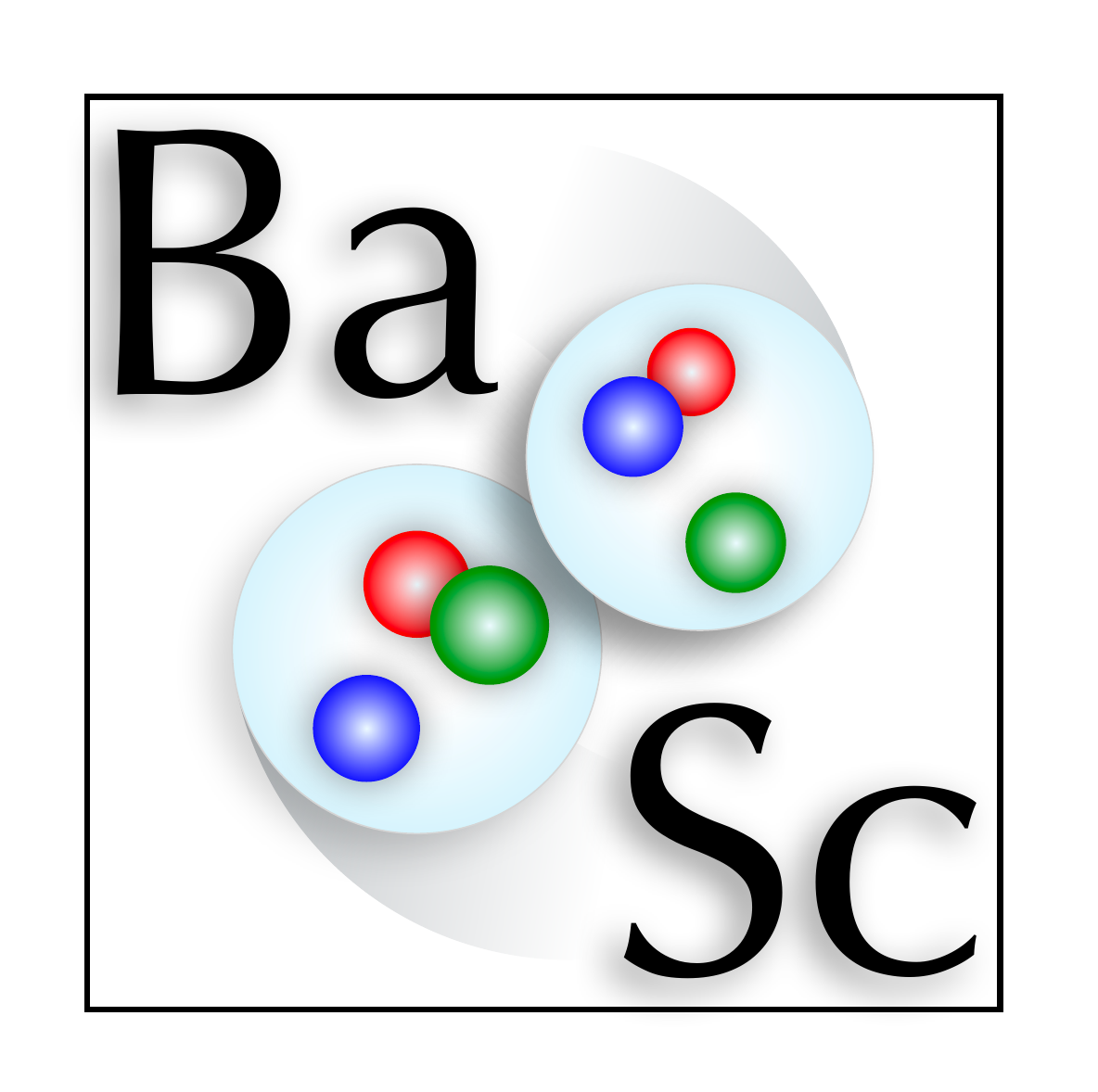}}};
\end{tikzpicture}

\date{\today}

\begin{abstract}
We present a lattice QCD determination of the isosinglet two-nucleon partial waves beyond the $S$ wave at an SU(3) flavor-symmetric point with $\mpi = \mK \approx 714$~MeV.  Working with the L\"uscher quantization condition for coupled partial waves across several non-zero total momenta, we separate the measured levels into the two isosinglet parity sectors, the even-parity spin-triplet
sector ($\TSo$--$\TDo$, $\TDt$, $\TDh$) and the odd-parity spin-singlet sector ($\SPo$, $\SFh$), and fit each with a family of $K$-matrix parametrizations. The $J=1$ mixing angle in the Blatt--Biedenharn convention is determined to be $\epsone = h\,\psq/m_N^2$ with $h = 7.6\,(1.8)$.
The $\TSo$ channel is attractive but does not bind, with a virtual state at $\Ecm - 2\mN = -7.5\,^{+1.6}_{-2.2}$~MeV, corresponding to a scattering length $a(\TSo) = -1.35\,^{+0.15}_{-0.17}$~fm.
The $D$ waves are weak, below $10^\circ$ over the fitted range.  In the odd-parity sector $\SPo$ is repulsive, reaching $\delta \approx -66^\circ$ at the top of the fitted range, while the $\SFh$ wave is consistent with zero, with $\vert \delta(^1 F_3 ) \vert < 3.1^{\circ}$ at the top of the fitted range.
\end{abstract}

\maketitle

\input{sections/intro}
\input{sections/lattice}

\input{sections/formalism}

\input{sections/methods}
\input{sections/results_dwaves}   
\input{sections/results_sd}

\input{sections/results_pf}
\input{sections/discussion}
\input{sections/conclusions}

\begin{acknowledgments}
We thank Jeremy Green for pointing out the mismatch of sign conventions for the $^3S_1-^3D_1$ mixing angle. JM will also like to thank Ra\'{u}l Brice\~{n}o, Zohreh Davoudi, Thomas Richardson, and Felipe Ortega-Gama for discussions relevant to this work, and Jeremy Green for thoughtful comments on the manuscript. 

The results presented here utilized:
the Summit Supercomputer at Oak Ridge Leadership Computing Facility at the Oak Ridge National Laboratory, which is supported by the Office of Science of the U.S. Department of Energy under Contract No. DE-AC05-00OR22725;
the Lassen Supercompuer through the LLNL Multiprogrammatic and Institutional Computing program for Grand Challenge allocations;
the Frontera Supercomputer~\cite{frontera} at the Texas Advanced Computing Center (TACC);
the Perlmutter Supercomputer at the National Energy Research Scientific Computing Center (NERSC), a Department of Energy Office of Science User Facility using NERSC awards NP-ERCAP0021598, NP-ERCAP0017492, and NP-ERCAP0015497.

The \texttt{chroma\_laph} and \texttt{last\_laph} libraries were used to perform the sLapH calculations, making use of \texttt{QDP++} and CHROMA~\cite{Edwards:2004sx} software libraries.
The quark propagator solves were performed with the QUDA library~\cite{Clark:2009wm,Babich:2011np,quda:software} and the final contractions used \texttt{contraction\_optimizer}~\cite{contraction_optimizer}.
The correlation function analysis code makes use of \texttt{lsqfit}~\cite{lsqfit}, \texttt{gvar}~\cite{gvar} and TwoHadronsInBox~\cite{Morningstar:2017spu}.

This work was supported in part by the Maryland Center for Fundamental Physics and the College of Computer, Mathematical, and Natural Sciences at the University of Maryland, College Park (JM).
This work was supported in part by the National Science Foundation (NSF) [Any opinions, findings, and conclusions or recommendations expressed in this material are
those of the author(s) and do not necessarily reflect the views of the NSF.]:
Through the FRHTP program under award No. PHY-2402275 (JM);
The Graduate Research Fellowship Program under Grant No. DGE-2040435 (JM);
An NSF Faculty Early Career Development Program (CAREER) under award PHY-2047185 (AN);
Under NSF awards PHY-2514831, OAC-2311430, and OAC-2608348 (CM and JPM);
This work was supported in part by the Swiss National Science Foundation (SNSF) through grant No. 200021-236432 (FRL).
This work was supported in part by the U.S. Department of Energy (DOE), Office of Science, Office of Nuclear Physics:
under contract number DE-AC02-05CH11231 (ML, JM, AWL);
the DOE Topical Collaboration “Nuclear Theory for New Physics”, award No. DE-SC0023663 (ML, CM, JM, AN, AWL);
the Office of Workforce Development for Teachers and Scientists, Office of Science Graduate Student Research (SCGSR) program (JM), administered by the Oak Ridge Institute for Science and Education (ORISE) for the DOE. ORISE is managed by ORAU under contract number DESC0014664.
This work is supported by Lawrence Livermore National Security, LLC DE-AC52-07NA27344 (PV). The work of JB is supported by the European
Research Council (ERC) consolidator grant StrangeScatt-101088506.

\end{acknowledgments}

\appendix
\input{sections/appendix}

\bibliography{refs}

\end{document}

%% file: macros.tex
\newcommand{\pw}[3]{\ensuremath{{}^{#1}\!#2_{#3}}}
\newcommand{\SSo}{\pw{1}{S}{0}}
\newcommand{\TSo}{\pw{3}{S}{1}}
\newcommand{\TDo}{\pw{3}{D}{1}}
\newcommand{\TDt}{\pw{3}{D}{2}}
\newcommand{\TDh}{\pw{3}{D}{3}}
\newcommand{\SPo}{\pw{1}{P}{1}}
\newcommand{\SFh}{\pw{1}{F}{3}}
\newcommand{\SHf}{\pw{1}{H}{5}}

\newcommand{\epsone}{\ensuremath{\epsilon_1}}
\newcommand{\epsbar}{\ensuremath{\bar\epsilon_1}}

\newcommand{\psq}{\ensuremath{p^{*2}}}
\newcommand{\pst}{\ensuremath{p^{*}}}
\newcommand{\Ecm}{\ensuremath{E^{*}}}
\newcommand{\kcot}[1]{\ensuremath{p^{*}\cot\delta_{#1}}}
\newcommand{\Ktinv}{\ensuremath{\widetilde{K}^{-1}}}
\newcommand{\Kt}{\ensuremath{\widetilde{K}}}
\newcommand{\mpi}{\ensuremath{m_\pi}}
\newcommand{\mK}{\ensuremath{m_K}}
\newcommand{\mN}{\ensuremath{m_N}}
\newcommand{\Ptot}{\ensuremath{\bm{P}}}
\newcommand{\Psq}{\ensuremath{\bm{P}^2}}
\newcommand{\chidof}{\ensuremath{\chi^2/\mathrm{dof}}}
\newcommand{\dchisq}{\ensuremath{\Delta\chi^2}}
\newcommand{\su}[1]{\ensuremath{\mathbf{#1}}}
\newcommand{\tenbar}{\ensuremath{\overline{\mathbf{10}}}}

\newcommand{\jmrep}[2]{%
  \textcolor{purple!70!black}{#1 \sout{#2}}%
}
\definecolor{lilac}{HTML}{967BB6}
 
\newcommand{\awl}[1]{\textcolor{red!70!black}{[AWL: #1]}}
\newcommand{\andre}[1]{\textcolor{blue}{#1}}

\usepackage[normalem]{ulem}

%% file: sections/intro.tex

\section{Introduction}
\label{sec:intro}

The low-energy nucleon--nucleon ($NN$) interaction is a central ingredient in microscopic descriptions of nuclei~\cite{Epelbaum:2008ga,Machleidt:2011zz,Lynn:2019rdt,Stroberg:2019mxo,Hammer:2019poc,Hergert:2020bxy,Tews:2022yfb},
calculations of nuclear matter~\cite{Hebeler:2015hla,Drischler:2021kxf},
solar fusion~\cite{Acharya:2024lke}, 
and predictions of nuclear matrix elements used for precision and fundamental symmetry tests of the Standard Model~\cite{Davoudi:2020ngi,Cirigliano:2022rmf,Cirigliano:2022oqy,Acharya:2023swl}.
Lattice Quantum Chromodynamics (LQCD) is a non-perturbative framework that enables systematically improvable calculations of the properties and interactions of nucleons directly from the quark and gluon degrees of freedom of QCD.
LQCD calculations enable a quantitative connection between QCD and low-energy nuclear effective field theories (EFTs)~\cite{Beane:2008ia,Drischler:2019xuo} such that the low-energy-constants (LECs) encoding the strength of the EFT operators can be matched to first-principles QCD rather than to experimental data alone.
This is a necessary first step toward
\emph{ab initio} predictions for systems---multi-nucleon, hypernuclear,
and electroweak---where experimental results are sparse or
absent~\cite{Beane:2010em,Detmold:2019ghl,Drischler:2019xuo,Davoudi:2020ngi,Tews:2022yfb,Davoudi:2022bnl}.
Precise calculations of single-nucleon properties~\cite{Chang:2018uxx,Gupta:2018qil,Alexandrou:2019brg,Park:2021ypf,Bali:2023sdi,Djukanovic:2024krw,Wang:2025nsd} have enabled first constraints on single-nucleon LECs, albeit with some tension~\cite{Hall:2025ytt} with phenomenologically extracted LECs~\cite{Hoferichter:2015tha,Hoferichter:2015hva,Siemens:2016jwj}.

Within the last two decades, the field has made significant strides in the calculation of two-nucleon scattering amplitudes following the first LQCD calculation of an $NN$ correlation function with dynamical quarks~\cite{Beane:2006mx}.
As LQCD calculations are carried out in a finite, Euclidean spacetime, a finite-volume (FV) quantization condition (QC)~\cite{Luscher:1986pf,Luscher:1990ux}, with generalizations to coupled channel particles with spin, higher partial-waves and non-zero total momentum~\cite{Rummukainen:1995vs,Kim:2005gf,He:2005ey,Luu:2011ep,Hansen:2012tf,Briceno:2014oea}, is used to relate the two-particle FV spectrum to the infinite volume scattering amplitudes (see Refs.~\cite{Beane:2003da,Briceno:2012yi,Briceno:2013lba,Briceno:2013bda} focussed on di-nucleons).
While formally straight forward, it is notoriously difficult to compute the $NN$ amplitudes due to an exponentially severe Signal-to-Noise (S/N) degradation of baryonic correlation functions~\cite{Parisi:1983ae,Lepage:1989hd}, so far limiting calculations to heavier than physical quark masses~\cite{Yamazaki:2011nd,NPLQCD:2011naw,Yamazaki:2012hi,Beane:2012vq,NPLQCD:2013bqy,Yamazaki:2015asa,Berkowitz:2015eaa,Wagman:2017tmp,Horz:2020zvv,Amarasinghe:2021lqa,Green:2022rjj,Detmold:2024iwz,BaryonScattering:2025ziz,Chakraborty:2026zeq,Wang:2026kab,Zhang:2026cco} and outside the range where $NN$ EFT is expected to be applicable~\cite{Epelbaum:2002gb,Beane:2002xf}, though we note that the first LQCD calculation of $NN$ scattering with a pion mass as light as $m_\pi\approx200$~MeV very recently appeared in the literature~\cite{BaryonScattering:2026voj,BaryonScattering:2026nqj}.

These challenges inspired the development of an alternative method known as the HAL QCD Potential method~\cite{Ishii:2006ec,Ishii:2012ssm,HALQCD:2018gyl,Aoki:2020bew} in which the $NN$ correlation functions are used to compute the Nambu-Bethe-Salpeter (NBS) wavefunction and solve for an $NN$ potential which can be used in the Schr\"odinger Equation to solve for the scattering amplitude.  This method has also been used with great success~\cite{Inoue:2010hs,Inoue:2011ai,HALQCD:2014okw,HALQCD:2018qyu,HALQCD:2019wsz} including predictions of the $\Omega\Omega$ system~\cite{Gongyo:2017fjb} that can been studied with heavy ion collisions~\cite{Morita:2016auo,ExHIC:2017smd,Morita:2019rph,Isshiki:2021bqh}.

The discrepancy between the nature of di-nucleons obtained with the HAL QCD potential method and the FV QC method on whether or not di-nucleons bind at heavy pion mass~\cite{Detmold:2007wk,Beane:2008ia,Beane:2008dv,Walker-Loud:2014iea,Savage:2016egr,Iritani:2016jie,Iritani:2017rlk,Beane:2017edf,Aoki:2017byw,Iritani:2018vfn}
is resolved if the $NN$ spectrum is determined with hermitian correlation matrices~\cite{Iritani:2018vfn,BaryonScattering:2025ziz} rather than the off-diagonal ones that the majority of previous FV QC calculations were based upon.
There is increasing evidence that the off-diagonal correlators are not sufficient to correctly identify the $NN$ spectrum when used on their own~\cite{BaryonScattering:2025ziz,Amarasinghe:2021lqa,Detmold:2024iwz}.

In addition to typically utilizing heavy quark masses, the LQCD calculations of $NN$ systems have predominately focused on the $S$-wave interactions.
The $P$-wave $NN$ interactions were studied with the HAL QCD potential~\cite{Murano:2013xxa}, a preliminary study of the low-lying $S$, $P$, $D$, and $F$ waves was performed in Ref.~\cite{Berkowitz:2015eaa},  a further analysis of $\SPo$ and $\SFh$ is given in Ref.~\cite{Green:2025rel}, and $\TSo$--$\TDo$ wave mixing was explored in Refs.~\cite{NPLQCD:2020lxg,Green:2022rjj}.
The results in Refs.~\cite{Berkowitz:2015eaa,NPLQCD:2020lxg} utilized off-diagonal correlation matrices and thus the results are likely plagued by uncontrolled systematic uncertainties due to contamination from excited states.
The isosinglet $\TSo$--$\TDo$ mixing parameter, $\epsone$, is essential as a direct window into the tensor force.
The question of whether the tensor force survives away from the physical quark-mass will help elucidate the emergence of nuclear structure from QCD as it enables the determination of short-distance $NN$ contributions to this mixing.

In this work we compute the interactions in higher partial waves using the same data as Ref.~\cite{Horz:2020zvv,BaryonScattering:2025ziz}, obtained at the SU(3) flavor-symmetric point with ${\mpi=\mK\approx714}$~MeV. At this point, the $NN$ amplitudes can be classified according to conserved irreducible representations (irreps) of SU(3). The isosinglet channel is purely $\tenbar$, whereas the isotriplet channel is purely $\su{27}$. Consequently, each phase shift reported here also applies to the several hyperon channels, including $\Sigma\Xi$ with $I=3/2$, and partially constrains several additional systems, including $\Lambda N$--$\Sigma N$, and $\Lambda\Sigma-N\Xi$.

Pushing past only the $S$-wave determination, we analyze the full isosinglet channel on this dataset. The generalized Pauli principle, $(-1)^{L}(-1)^{S+1}(-1)^{I+1}
= -1$, forces $L+S$ odd for $I=0$, so the isosinglet channel splits into two
decoupled sectors of energy levels: an even-parity spin-triplet sector containing the coupled
$\TSo$--$\TDo$ channel together with $\TDt$ and $\TDh$, and an odd-parity
spin-singlet sector containing $\SPo$ and $\SFh$.  We determine all of them,
including a rigorous extraction of a nonzero $\epsone$ by means of the
finite-volume quantization condition.

Three features make this analysis substantially harder than the $S$-wave
one, and much of what follows is about handling them.  First, moving-frame
little groups have no parity label, so both sectors populate identically
named irreps of the cubic group, and every one of the $232$ measured levels must be assigned to a
parity label before any fitting attempts.  Second, no irrep isolates the deuteron
channel, such that wherever $J^P = 1^+$ appears, the irreps can also belong to the $\TDh$ channel, and in moving
frames $\TDt$ as well. This results in a coupled four-wave fit, with the $D$ waves first constrained on the irreps where they appear alone.
Third, higher partial waves are kinematically suppressed: the median distance from a measured level to
the nearest non-interacting energy is $2.7$~MeV in the $S$--$D$ sector, with the
closest level sitting $0.07$~MeV away. Extracting kinematically suppressed waves in that
regime is a numerical problem as much as a physics one, and certain parametrizations can produce unphysical poles, which we diagnose and eliminate by construction. 

The paper is organized as follows.  Section~\ref{sec:lattice} describes the
ensemble, the spectra, and the level-identification procedure that
partitions them into parity sectors.  Section~\ref{sec:formalism} sets out
the finite-volume formalism and the $K$-matrix parametrizations, including
the mixing-angle conventions.  Section~\ref{sec:methods} defines the fits,
the error propagation, and the model-selection and systematics protocol.
Section~\ref{sec:results} presents the results sector by sector, with
the parametrization variations tried for each, and
Sec.~\ref{sec:discussion} compares the whole set with physical-point
phenomenology and collects the systematic checks.  Appendices collect the irrep
decompositions, the mixing-angle conversion, and fit-quality details.

%% file: sections/lattice.tex
\section{Lattice setup and finite-volume spectra}
\label{sec:lattice}

\subsection{Ensemble and spectroscopy}
\label{sec:lattice:ensemble}

We use an $N_f = 3$ ensemble with the CLS action~\cite{Bruno:2014jqa}: a non-perturbatively $\mathcal{O}(a)$ improved  clover-Wilson fermion action with a L\"uscher-Weisz gauge action~\cite{Luscher:1984xn}, tuned to an SU(3) flavor-symmetric
point, $\mpi = \mK \approx 714$~MeV.
The lattice volume is $48^3 \times 96$ lattice with
$a \approx 0.085$~fm~\cite{Bruno:2016plf}, so that $\mpi L \approx 14.8$.
This is the same ensemble used in the determination of the di-nucleon
spectrum and $S$-wave phase shifts~\cite{Horz:2020zvv,BaryonScattering:2025ziz}.
The pion mass and nucleon mass were determined to be
\begin{align}
am_\pi &= 0.310810(95)\, ,
\nonumber\\
am_N &= 0.70266(47)\, ,
\end{align}
using $N_{\rm cfg}\times N_{\rm tsrc}=1490\times8$ source times.

The construction of the correlation functions is described in detail in Refs.~\cite{BaryonScattering:2025ziz,Horz:2020zvv}; here we summarize the main details. Quark propagation is estimated with the
stochastic Laplacian--Heaviside (LapH) method~\cite{HadronSpectrum:2009krc,Morningstar:2011ka}:
quark fields are smeared with a Heaviside function of the
three-dimensional covariant Laplacian, and propagation is estimated
stochastically inside that low-mode subspace with noise diluted in time,
spin, and LapH-eigenvector index. This provides a stochastic estimate of all-to-all quark propagation such 
that every two-hadron Wick contraction --- including
annihilation and box diagrams --- are affordable, and the same quark lines
serve every operator, frame, and irrep. Correlation matrices are built
from bases of bilocal $NN$ operators, as described in Ref.~\cite{Morningstar_2013}.  Hexaquark operators are not included as they were found to not affect the low-lying $NN$ spectrum on this ensemble~\cite{BaryonScattering:2025ziz}.

The energies of stationary states in the finite-volume are determined using the Hermitian correlator matrix method~\cite{Fox:1981xz, Ishikawa:1982tb, Michael:1982gb, Michael:1985ne}. The finite-volume energies are resolved through elements of rotated Hermitian correlator matrix by solving a generalized eigenvalue problem (GEVP) by using the correlator at two different times 
\begin{equation}
    C(t_d) V = C(t_0)V \Lambda_d,
\end{equation}
where the columns of $V$ contain the eigenvectors and $\Lambda_d$ is the diagonal matrix containing the corresponding eigenvalues. An additional normalization on $V$ is enforced, such that $V^\dagger C(t_0)V =I$, with $I$ being the identity matrix. The two parameters, $t_0$ and $t_d$, must be chosen to ensure that the resulting pivoted matrix $D(t)$,
\begin{equation}
    D(t) = V^\dagger C(t) V,
\end{equation}
is diagonal within statistical errors for a large range in $t$ well beyond $t_d$.
The benefit of the GEVP is that the $n$th eigenvalue isolates the $n$th energy, free of contamination from the other states among the lowest $N$ ($n = 0, \dots, N-1$) that overlap well with our operator basis~\cite{Blossier:2009kd}.
Residual excited-state contamination, that is observed in $D(t)$ for $t$ in the range $\sim t_0-t_d$, comes from states with $n \geq N$ and potentially from states that couple only weakly to our operators.
To account for this residual contamination, Ref.~\cite{BaryonScattering:2025ziz}
introduced the \textit{conspiracy model} based on the observation that the excited states of $NN$ were well described by excited states of the single nucleon correlators: the $NN$ correlator model is built from the product of single nucleon correlators such that the number of excited states of $NN$ is fixed by the number used to describe $N$.  For both the $N$ and $NN$, the correlation functions are described by
a sum of exponentials with overlap factors $r_n = z_n/z_0$ with $z_n = \langle n \vert O\vert \Omega \rangle$, where $|\Omega\rangle$ is the vacuum, $A_n = \vert z_n \vert^2 $, and $\Delta_{n0} = E_n - E_0$,
\begin{equation}
    C(t) = A_0 e^{-E_0 t} [ 1 + \sum_{n\geq 1} \vert r_n\vert^2 e^{-\Delta_{n0}t} ]\, .
\end{equation}

\begin{figure*}
  \centering
  \includegraphics[width=\textwidth]{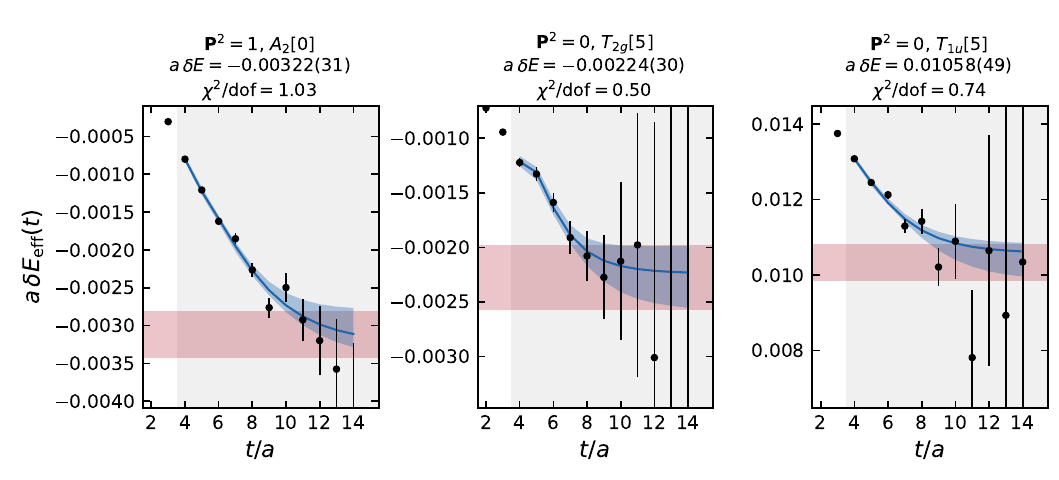}
  \caption{The conspiracy-model fits of three levels, $A_2[0]$ at $\Psq = 1$ (the coupled $\TSo$--$\TDo$ sector in a
  moving frame), $T_{2g}[5]$ ($\TDt$ and $\TDh$) and $T_{1u}[5]$ (the
  odd-parity sector).  Points are the
  effective energy of the ratio correlator,
  $\delta E_{\rm eff}(t) = \ln[R(t)/R(t+1)]$ with
  $R = C_{NN}/(C_{N}C_{N})$, in lattice units, while  the blue band is the fit
  over the fitted range $t/a = 4$--$15$ (shaded), and the red band is the
  resulting interaction energy $\delta E$, given with $\chi^2/{\rm dof}$
  above each panel.
  }
  \label{fig:conspiracy}
\end{figure*}

To construct the model for the $NN$ correlation function, the overlap factors are treated independently while the energies are parameterized as
\begin{equation}
E^{N_1^n N_2^m} = E_n^{N_1} + E_m^{N_2} + \delta_{nm}\, ,
\end{equation}
where $E^{N_i}_n$ is the energy of the $n^{th}$ state of nucleon $i$ and $\delta_{nm}$ is a small interaction energy between the $n^{th}$ state of $N_1$ and $m^{th}$ state of $N_2$.
This model also enables a simple estimation of all priors.  For the ground state interacting energy $\delta_{00}$, the effective mass of the ratio correlation function is used to estimate the mean value which is also used as the prior width in order for the prior to have minimal influence on the determined posteriors.
To determine the ground state energies, the fit is explored with a wide variety of choices of GEVP times $t_0$ and $t_d$, the number of excited states used to describe the single nucleon correlators, the choice of $t_{\rm min}$ used in the single and two nucleon correlators etc.  A final choice for all of these parameters is fixed uniformly for all irreps and diagonal correlators used in this work for which all analyses exhibit stability with respect to changes in the parameters.  See Ref.~\cite{BaryonScattering:2025ziz} for further details.
Fig.~\ref{fig:conspiracy} shows exemplary fits for three level selections used in this work, one of them in a moving frame.

\subsection{Frames, irreps, and the two isosinglet towers}
\label{sec:lattice:irreps}

\begin{figure*}[t]
  \centering
  \includegraphics[width=\textwidth]{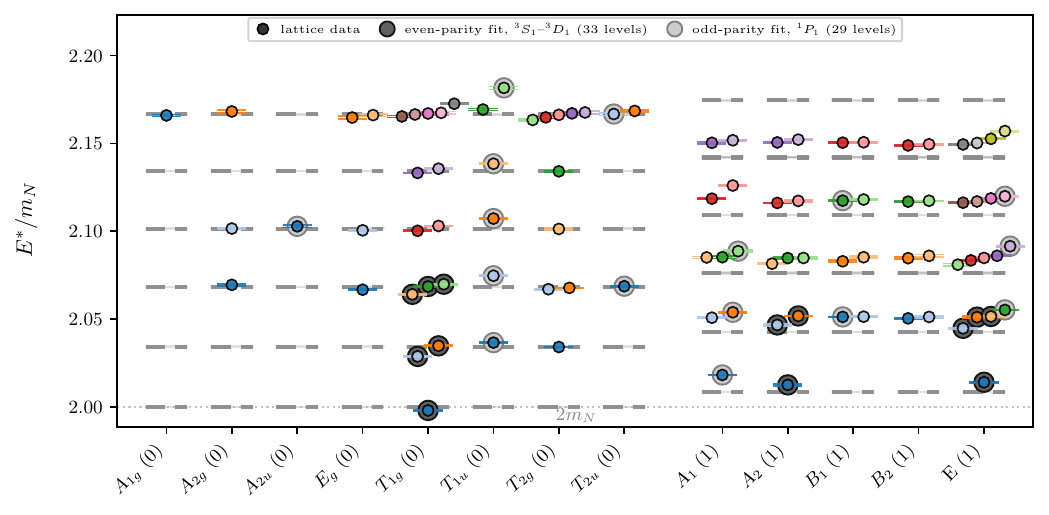}\\[2pt]
  \includegraphics[width=\textwidth]{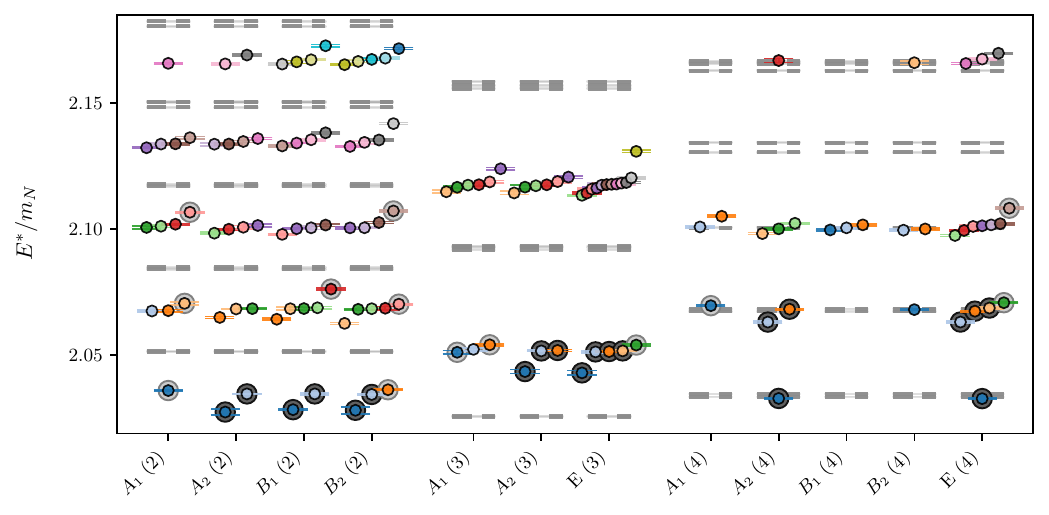}
  \caption{All $232$ measured levels across the $25$ frame/irrep spectra,
  before any classification; $\Psq = 0,1$ above and $\Psq = 2,3,4$ below,
  with independent vertical ranges.  Dashed grey lines are the
  non-interacting two-nucleon energies of each spectrum; colours distinguish
  levels within a column. Error bars are drawn on every level and are smaller than the markers for most of the data points. Rings mark the levels
  entering the two bootstrapped fits of the coupled sectors: dark grey the
  $33$-level even-parity selection and light grey the $29$-level odd-parity
  one, tabulated level by level in Tables~\ref{tab:levg2} and
  \ref{tab:levpf}; the twelve-level $D$-wave selection of
  Sec.~\ref{sec:results_dwaves} is not marked. }
  \label{fig:allspectra}
\end{figure*}

Energies are available for total momenta $\Psq = 0,1,2,3,4$ in units of
$(2\pi/L)^2$.
In the little-group naming convention of Refs.~\cite{Moore:2005dw,Morningstar_2013}, 232 levels from 25 frame/irrep spectra are available from little groups $O_h$, $C_{4v}$, $C_{2v}$, and $C_{3v}$, see Fig.~\ref{fig:allspectra}.  Levels are labelled 
$\Lambda[n]$ with the $n$th level of cubic irrep $\Lambda$ counting from $0$.

For $I = 0$ the generalized Pauli principle
$(-1)^{L}(-1)^{S+1}(-1)^{I+1} = -1$ requires $L + S$ odd, which is
satisfied in two ways. Even $L$ with $S = 1$ gives the positive-parity spin-triplet sector: the coupled $\TSo$--$\TDo$ channel with deuteron quantum numbers $J^P = 1^+$, together with $\TDt$ and $\TDh$.  
Odd $L$ with $S = 0$ gives the negative-parity spin-singlet sector: $\SPo$, $\SFh$, and $\SHf$.  The two sectors do not mix in infinite-volume scattering or in the finite-volume spectrum.  Within the odd-parity sector there is likewise no infinite-volume mixing, since $\SPo$ and $\SFh$ have different $J$; they are coupled only through shared finite-volume irreps.

The irrep-to-partial-wave content follows from Ref.~\cite{Briceno:2013lba,Briceno:2013bda}; Table~\ref{tab:irreps}
lists the content relevant to this work, and the complete decomposition is given in
Appendix~\ref{app:irreps}.  Two features of that table inform our analysis strategy.  First, no irrep
isolates the deuteron channel: wherever
$J^P = 1^+$ appears, $\TDh$ appears with it, and in moving frames $\TDt$ as
well, so the $\TSo$--$\TDo$--$\TDt$--$\TDh$ system must be considered
together.  Second, one-to-one relations between irreps
and partial waves exist, specifically $E_g$ and the moving-frame $A_1$
for $\TDt$, $A_{2g}$ for $\TDh$, $A_{2u}$ and $T_{2u}$ for $\SFh$, allowing them to be constrained individually.

\begin{table}[t]
  \centering
  \caption{Partial-wave content of the isosinglet irreps used in this work,
  in lattice labels.  Rows containing the $J^P = 1^+$ ($\TSo$--$\TDo$)
  block are the ones that constrain the deuteron pole and the mixing
  angle; rows containing a single
  partial wave are used to initially constrain waves.
  Note the odd-parity label swap relative to the continuum
  labelling ($1^- \to A_1 + E$ in lattice labels).  Full table in
  Appendix~\ref{app:irreps}. 
  }
  \label{tab:irreps}
  \begin{ruledtabular}
  \begin{tabular}{lll}
  frame & irrep & content \\
  \colrule
  \multicolumn{3}{c}{\textit{even parity, $S=1$}} \\
  $\Psq = 0$   & $T_{1g}$          & ($\TSo$--$\TDo$) $\oplus$ $\TDh$ \\
               & $E_g$             & $\TDt$ \\
               & $T_{2g}$          & $\TDt \oplus \TDh$ \\
               & $A_{2g}$          & $\TDh$ \\
  $\Psq = 1,4$ & $A_2$             & ($\TSo$--$\TDo$) $\oplus$ $\TDh$ \\
               & $E$               & ($\TSo$--$\TDo$) $\oplus$ $\TDt \oplus \TDh$ \\
               & $A_1$             & $\TDt$ \\
               & $B_1, B_2$        & $\TDt \oplus \TDh$ \\
  $\Psq = 2$   & $A_2, B_1, B_2$   & ($\TSo$--$\TDo$) $\oplus$ $\TDt \oplus \TDh$ \\
  $\Psq = 3$   & $A_2$             & ($\TSo$--$\TDo$) $\oplus$ $\TDh$ \\
               & $E$               & ($\TSo$--$\TDo$) $\oplus$ $\TDt \oplus \TDh$ \\
  \colrule
  \multicolumn{3}{c}{\textit{odd parity, $S=0$}} \\
  $\Psq = 0$   & $T_{1u}$          & $\SPo \oplus \SFh$ \\
               & $A_{2u}, T_{2u}$  & $\SFh$ \\
  $\Psq = 1,4$ & $A_1$             & $\SPo \oplus \SFh$ \\
               & $E$               & $\SPo \oplus \SFh$ \\
               & $B_1, B_2$        & $\SFh$ \\
  $\Psq = 2,3$ & $A_1$, $B/E$      & $\SPo \oplus \SFh$ \\
               & $A_2$             & $\SFh$ \\
  \end{tabular}
  \end{ruledtabular}
\end{table}

For degenerate nucleons, the relative-coordinate inversion is an exact symmetry, even in moving frames, and the quantization condition block-diagonalizes into even-$L$ and odd-$L$ sectors: there is no dynamical parity mixing. The little groups of moving frames, however, have no definite parity label, so the two sectors populate irreps with the same names and both sets of levels appear in the same measured spectrum.  Every level must therefore be assigned to a parity sector, allowing a separation of levels for fitting various waves, which is achieved using the wave content of Eq.~\eqref{eq:slopeweights} (Sec.~\ref{sec:waves}).

%% file: sections/formalism.tex
\section{Finite-volume formalism}
\label{sec:formalism}

\subsection{\label{sec:QC}Quantization condition}

Finite-volume two-particle energies are related to infinite-volume scattering amplitudes through
the two-body quantization
condition~\cite{Luscher:1986pf,Luscher:1990ux,Rummukainen:1995vs, Leskovec_2012, Brice_o_2016,Morningstar:2017spu},
\begin{equation}
  \det\!\left[\,\Ktinv(\Ecm) - B^{(\Ptot,\Lambda)}(\Ecm)\,\right] = \det\!\left[ \Omega (\Ecm)\right]= 0 ,
  \label{eq:qc}
\end{equation}
imposed separately for each total momentum $\Ptot$ and little-group irrep
$\Lambda$. 
In order to determine the center-of-momentum (COM) energy $\Ecm$,
we first determine the two nucleon lab-frame energy with the continuum dispersion relation, see Ref.~\cite{Hansen:2024cai} for a discussion of this choice,
\begin{equation}
E_{NN} = E_N(\mathbf d_1) + E_N(\mathbf d_2) + \delta E_{00} ,
\end{equation}
with the single nucleon energies
\begin{equation}
    E_N(\mathbf d) = \sqrt{\mN^2 + \mathbf d^{\,2} (2\pi/L)^2},
\end{equation}
and $\mathbf{d}$ and integer triplet.  The ground state interacting energy $\delta E_{00}$ is determined from the 
global fit of the correlators in a given irrep and level and $m_N$ is taken from a fit of the single nucleon correlator at rest.
The COM energy is then determined from this resulting lab-frame
\begin{equation*}
(E^*)^2 = E_{NN}^2 - \mathbf{P}^2\, .
\end{equation*}

All effects of the geometry are encoded in the box matrix, whose elements in the
$|J m; L S\rangle$ basis are
\begin{multline}
  B^{(\Ptot)}_{J'm'L'S';\,JmLS} = \delta_{S'S}
  \sum_{m_{L'}, m_S, m_L}
  \langle J'm' | L'm_{L'}, S m_S\rangle \\
  \times \langle L m_L, S m_S | J m \rangle\,
  W^{(\Ptot,\gamma)}_{L'm_{L'};\,L m_L}(p^{*2}) ,
  \label{eq:boxmatrix}
\end{multline}
with $W$ built from the boosted Rummukainen--Gottlieb--L\"uscher zeta
functions $\mathcal{Z}_{lm}$ for the appropriate frame~\cite{Rummukainen:1995vs}.  We evaluate $B$
with the \textsc{TwoHadronsInBox} software~\cite{Morningstar:2017spu}. We truncate the basis at
$L \le 2$ in the even-parity sector and $L \le 3$ in the odd-parity sector;
the effect of the omitted $\SHf$ subduction is examined in
Sec.~\ref{sec:results_pf:hwave}.

\subsection{$K$-matrix parametrizations}
\label{sec:formalism:kmatrix}

The diagonal elements of the $K$ matrix are related to phase shifts in a standard barrier-stripped form,
\begin{equation}\label{eq:ktinv}
\Ktinv_{\ell} = p^{*2\ell+1} \cot\delta_\ell \, ,
\end{equation}
where $p^*$ is is the relative momentum in the COM frame and the elastic threshold begins at \jmrep{$p^{*2}=0$}{$p^*2=0$}.

For the single waves in both the uncoupled and coupled variations, we use a family of parameterizations that is akin to the standard effective range expansion (ERE) cast as a polynomial in s (or in $p^{\star 2}$), for example
\begin{align}
\label{eq:kinv_ere}
\Ktinv_\ell / m_N^{2\ell+1} &= \sqrt{\tilde{s}} ( A + Bx + Cx^2 )\, ,
\nonumber\\
x&=4p^{\star2}/m_N^2 =\tilde{s}-4\, ,
\end{align}
where we use at most three coefficients.  We have defined the dimensionless Mandlestam variable $\tilde{s} = s/m_N^2$.
The leading order zero of these parameterizations sits at $E^\star = 0$. The factor of $\sqrt{\tilde{s}}$ accounts for the relativistic normalization of the scattering amplitude. This form is advantageous as it tames the appearance of spurious poles.\footnote{By a spurious pole we mean a zero of $\Ktinv_{\ell}$ inside the fitted window, i.e. a crossing of $\delta_\ell=90^{\circ}$ above threshold, that a flexible parametrization of a kinematically suppressed wave can place next to a level where the data are sparse.  The zero produces one additional root of the quantization condition, of width $\mathcal{O}(p^{*2\ell+1})$, which is preferred by the fitting routine. These are not physical bound states and are not supported by the data.}

For the coupled $J^P = 1^+$ channel, whose $2 \times 2$ block of $\Ktinv$ we refer to as the $J^P=1^+$ or deuteron block, we utilize the Blatt--Biedenharn (BB) basis~\cite{Blatt:1952zz},

\begin{equation}
  \Ktinv = P\,O(\epsone)
  \begin{pmatrix} \Ktinv_{\alpha} & 0 \\ 0 & \Ktinv_{\beta}/p^{*4} \end{pmatrix}
  O(\epsone)^{\top} P ,
  \label{eq:bbblock}
\end{equation}
with $O(\epsone)$ the $2\times2$ rotation matrix
\begin{equation}
        O(\epsone) = \begin{pmatrix} \cos\epsone & -\sin\epsone \\ \sin\epsone & \cos\epsone \end{pmatrix},
\end{equation}
and \begin{equation}
    P = {\rm diag}(1,\, p^{*2})\, .
\end{equation}
The mixing angle taken to leading order in the energy expansion is given by
\begin{equation}
  \epsone(\psq) = h\, \psq /m_N^2.
  \label{eq:thetalinear}
\end{equation}
The single fitted mixing parameter is thus the dimensionless slope $h$.
The effect of including
a $p^{*4}$ term is tested in Sec.~\ref{sec:results_sd:mixing}.
For the BB parametrization, the $\alpha$ and $\beta$ wave are the two eigenstates of the scattering matrix, where at low energies
the $\alpha$ wave is predominately $S$ wave with a small admixture of the $D$ wave, with the $\beta$ wave the opposite arrangement. We parametrize each using Eq.~\eqref{eq:kinv_ere} where $\alpha$ utilizes the $\ell=0$ barrier factors and $\beta$ the $\ell=2$ barrier factors, with coefficients $A(\alpha)$, $B(\alpha)$, $C(\alpha)$ and $A(\beta)$.

Phenomenological partial-wave analyses quote the Stapp, or nuclear-bar,
convention~\cite{Stapp:1956mz}.  The two are related at every energy by
\begin{align}
  \bar\delta_S + \bar\delta_D &= \delta_{1\alpha} + \delta_{1\beta} ,
  \label{eq:sumrule} \\
  \sin 2\epsbar &= \sin 2\epsone \, \sin(\delta_{1\alpha} - \delta_{1\beta}) ,
  \label{eq:mixconv}
\end{align}
where $\epsone$ is the BB mixing angle.  The
second relation matters when comparing with phenomenology: as the two
eigenphases approach each other the bar mixing angle is suppressed
regardless of how large $\epsone$ is.

%% file: sections/methods.tex
\section{Analysis methods \label{sec:methods}}

We describe two challenges in relating the measured spectrum to the parameters of the $K$ matrix through the quantization condition, Eq.~\eqref{eq:qc}.
The first is level identification.  No irrep used here contains a single
wave of the $J^P = 1^+$ block, and in the moving frames both parity sectors
appear in the same irrep. Equation ~\eqref{eq:qc} for a given frame and irrep
therefore has several roots near each non-interacting shell (the free two-nucleon energy for a given pair of back-to-back momenta), one for every
wave the shell subduces, and the box matrix diverges at every such shell.
Each measured level has to be matched to one of these roots, and a level a
few MeV from a free energy may be the $\TSo$ level, a $D$-wave level, or a
level of the other parity sector.  An incorrect identification of a level usually results in challenges in the $\chi^2$ minimization.
We discuss overcoming this challenge in Sec.~\ref{sec:methods:chisq}.

The second challenge is related to the number of parameters describing the $K$ matrix.  The $D$ and $F$ waves are
suppressed by the barrier factors $p^{*2\ell+1}$ of Eq.~\eqref{eq:ktinv},
and so the levels only weakly constraint them, supporting at most a few coefficients
of Eq.~\eqref{eq:kinv_ere} per wave.
A parametrization with too much freedom can lead to a zero of $\Ktinv$ inside the
fitted window of $E^*$.  
The number of $K$-matrix coefficients to keep for each wave 
needs to be carefully chosen based on each irrep data-set.
This is discussed further in Sec.~\ref{sec:methods:aic}.

\subsection{$\chi^2$ minimization \label{sec:methods:chisq}}

We use a combination of the ``spectrum method'' and the ``determinant residual'' method, both described in Ref.~\cite{Morningstar:2017spu}, for our analysis.  With the spectrum method, the $\chi^2$ is constructed in $\psq$ space.
The determinant residual is used to assist in the construction of the predicted values of $\psq$ from the quantization condition (QC), Eq.~\eqref{eq:qc} that involves inverting the $\tilde{K}$-matrix:
\begin{align}\label{eq:chisq}
&\chi^2 = \sum_{ij} r_i\, \left[C^{-1}\right]_{ij} r_j ,&
&r_i = \psq_i(\text{data}) - \psq_i(\text{QC})\, .&
\end{align}
While the correlation functions for each level in each irrep/frame are fit independent of each other, bootstrap resampling is used to build the covariance matrix in $\psq$ space to retain correlations between them.

\subsection{Model selection \label{sec:methods:aic}}

In order to come up with our best prediction for the various partial waves, we use a number of different parameterizations of $\Ktinv$ and then we utilize the Akaike Information Criterion,
\begin{equation}
  \mathrm{AIC} = \chi^2 - 2\,n_{\rm dof}\, ,
  \label{eq:aic}
\end{equation}
to perform a weighted model average of the various parameterizations with relative weight $\exp(-\mathrm{AIC}/2)$.
The final statistical uncertainty is taken from the weight with the lowest AIC and the spread of other models is used to determine the systematic uncertainty.

For the highest weight model, $N_{\rm bs}=1000$ resamplings are used to determine the statistical error and the $16$th and $84$th quantiles are used to quote the error on the parameters: $x^{+(p_{84}-x)}_{-(x-p_{16})}$.
For the other parameteraizations that are not bootstrapped, linear error propagation with the Hessian is used to quote uncertainties.

\subsection{Partial wave identification \label{sec:waves}}

Identifying which partial wave dominantly contributes to a given energy level can be challenging.
At each root of Eq.~\eqref{eq:qc}, the matrix $\Omega(\Ecm) = \Ktinv - B$ has a null vector such that $\Omega v=0$ with the components, $v_i$, coming from a given partial wave that overlaps with the given irrep, and labeled by $i=(J,L,S)$.
Ref.~\cite{Woss:2020ayi} proposes using the magnitudes $|v_i|$ to determine which partial wave most strongly overlaps with a given root.
The challenge we've found with this strategy as we've constructed Eq.~\eqref{eq:qc} is that the rows of $\Omega$ carry barrier factors $\sim p^{*2L+1}$.  However, a change of normalization conventions of $\Ktinv$ (and $B$ respectively), which has no effect on the location of the root, changes the relative weights $|v_i|$ and so these raw weights are not physically meaningful.

We therefore build upon the proposal of Ref.~\cite{Woss:2020ayi} in the following way.  Instead of using $|v_i|$, we use the slope of the quantization condition at the root
\begin{equation}
    \lambda'(\Ecm) = v^\dagger \frac{d \Omega}{d \Ecm}v = \sum_i^n v_i \big( \frac{d \Omega}{d \Ecm} v \big)_i.
\end{equation}
We can then define a weight
\begin{equation}
  w_i \;\propto\; \left| v_i \left(\frac{d\Omega}{d\Ecm}\, v\right)_{\!i} \right| ,
  \label{eq:slopeweights}
\end{equation}
normalized to $\sum_i w_i = 1$,
which identifies how much a given component of $v_i$ is shifting $\Omega$ away from 0 at a given root, thus identifying which partial wave has the strongest influence on the location of the root.
This definition is
invariant under the row and column rescalings that affect $|v_i|^2$, as seen by barrier-factor conventions ($p^{* 2\ell+1}$ normalizations in $K$).

\begin{table}[t]
  \centering
  \caption{Level identification in the rest-frame $T_{1g}$ irrep, the
  clearest illustration of why Eq.~\eqref{eq:slopeweights} is needed.  Raw
  eigenvector weights call the two lowest levels $\TDo$-dominated even
  though level $0$ is the near-threshold $\TSo$ level; the
  slope-participation weights give the correct assignment.}
  \label{tab:t1gassign}
  \begin{ruledtabular}
  \begin{tabular}{ccccc}
  level & $\Ecm/\mN$ & $|v_i|^2$ & $w_i$(slope)  & assignment \\
  \colrule
  0 & 1.998 & 98\% $\TDo$  & 99.8\% $\TSo$ & $\TSo$ \\
  1 & 2.029 & 98\% $\TDo$  & 99.3\% $\TSo$ & $\TSo$ \\
  2 & 2.035 & 99\% $\TDh$  & 85.0\% $\TDh$ & $\TDh$ \\
  3 & 2.064 & 97\% $\TDo$  & 79.8\% $\TSo$ & $\TSo$ \\
  4 & 2.069 & 83\% $\TDo$  & 72.9\% $\TDo$ & $\TDo$ \\
  5 & 2.070 & 99\% $\TDh$  & 97.1\% $\TDh$ & $\TDh$ \\
  \end{tabular}
  \end{ruledtabular}
\end{table}

\begin{figure}[t]
  \centering
  \includegraphics[width=\columnwidth]{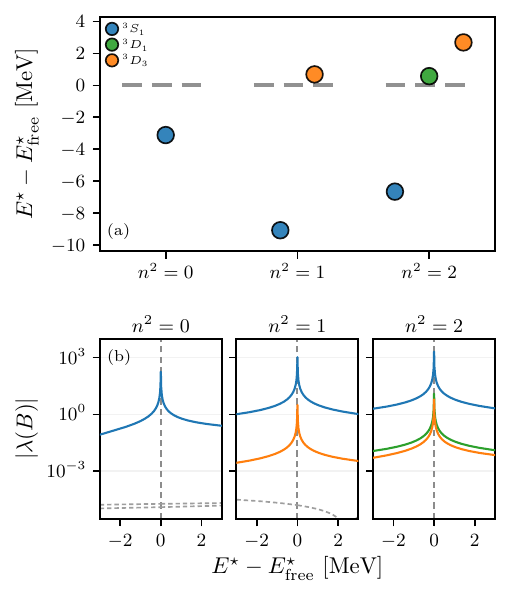}
  \caption{Rest-frame $T_{1g}$ levels, shown as the shift of each level from
  \emph{its own} non-interacting shell (dashed grey), in MeV.  $T_{1g}$
  subduces $J=1$ once and $J=3$ once, so the $J$ content of each free shell
  fixes how many levels to expect --- $1$, $2$ and $3$ for $n^2 = 0,1,2$ ---
  and the observed count matches.  Colors are the assigned wave
  (Sec.~\ref{sec:waves}); the $\TSo$ levels sit below the non-interacting energy,
  and the $D$-wave levels just above it, within $3$~MeV.  Statistical errors on the levels are $0.3$--$0.6$~MeV,
  comparable to the marker size, and are not drawn.  Panel (b) shows the
  box-matrix pole counting of the text, $|\lambda(B)|$ for the eigenvalues
  of $B$ through each free shell, where an eigenvalue with a pole spikes and
  one without runs flat (grey dashed), coloured by the dominant wave of the
  eigenvector.
  }
  \label{fig:t1gschematic}
\end{figure}

In Table~\ref{tab:t1gassign}, we compare our partial wave identification procedure to using $|v_i|$ as suggested in Ref.~\cite{Woss:2020ayi}, in the rest-frame $T_{1g}$ irrep.
The number of levels reflects free-shell multiplicities, while their wave content reflects dynamics.  The $n^2=1$ noninteracting shell contains one predominantly $S$-wave and one predominantly $D$-wave $T_{1g}$ embedding. A simple Clebsch--Gordan decomposition shows that the latter contains $40\%$ $\TDo$ and $60\%$ $\TDh$ in the free theory. Thus, level~2 could originate from either partial wave, with the data favoring the $\TDh$ interpretation. The first $\TDo$-dominated level appears at $n^2 = 2$ (level 4), whose richer shell subduces $J=1$ twice. Figure~\ref{fig:t1gschematic} shows the resulting level counting.

We verified the assignment with a third, fit-independent method: counting
the poles of the box matrix at $\Kt = 0$, drawn in
Fig.~\ref{fig:t1gschematic}(b).  The box matrix diverges at every
non-interacting energy, and the counting follows from what that divergence
does to the quantization condition.  Approaching a free shell,
$\Delta\Ecm \equiv \Ecm - \Ecm_{\rm free} \to 0$, an eigenvalue of $B$ either
has a pole behaving as $R/\Delta\Ecm$ or stays finite; $\Ktinv$ is smooth there, so each diverging eigenvalue must sweep past it and produce exactly one root beside the shell, and each finite one produces none.  Counting the eigenvalues of $B$ that diverge therefore counts the levels the shell will produce, and the eigenvectors contain the information about these partial waves.  We find one pole at $n^2 = 0$, two at $n^2 = 1$ and three at $n^2 = 2$, matching the level count shell by shell, with dominant waves in the order $\TSo$; $\TSo, \TDh$; $\TSo, \TDo, \TDh$ --- the same assignment from $w_i$ listed in Table~\ref{tab:t1gassign}. The $n^2 = 1$ shell has a single $D$-wave slot; $n^2 = 2$ saturates the $D$-wave sector ($J=1$ twice, $J=3$ once) and admits a $\TDo$-dominated level.  The residue $R$ measures how close the pole is crossed as $\Delta \Ecm \rightarrow 0$.  The $D$-wave poles have residues $\propto p^{*4}$ and are correspondingly narrow, thus resolving them requires approaching the free energy to $|\Ecm - \Ecm_{\rm free}| \lesssim 10^{-5}$. 

%% file: sections/results_dwaves.tex
\section{Results \label{sec:results}}

For each irrep and parity sector, we parameterize the inverse $\tilde{K}$-matrix according to Eq.~\eqref{eq:kinv_ere} to different orders in the threshold expansion. In Table~\ref{tab:fitsummary}, we list details of the best fit, determined by AIC weight, for the even and odd-parity sectors.
For the best fit, we require that $\Ktinv$ does not have a zero inside the fitted window, see Sec.~\ref{sec:formalism:kmatrix}.
For the even-parity sector, we compare fitting the $\TSo$--$\TDo$ and $D$ waves separately, versus together in a global analysis.
The level selections for each sector are tabulated in App.~\ref{app:fits:levels} and details about the partial-wave analysis are presented below.

\begin{table*}[t]
\caption{\label{tab:fitsummary}
The adopted fit of each sector.  ``coeff.'' is the number of coefficients of Eq.~\eqref{eq:kinv_ere} kept for each wave; for the coupled $J^P = 1^+$ block the waves are the Blatt--Biedenharn eigenchannels $\alpha$ and $\beta$ of Eq.~\eqref{eq:bbblock}, and the mixing slope $h$ of Eq.~\eqref{eq:thetalinear} is one further parameter.  Every adopted fit is bootstrapped with $N_{\rm bs} = 1000$ samples of the spectrum.
The number of ERE parameters determined in a fit is $n_{\rm par}$.}

\begin{ruledtabular}
\begin{tabular}{llcccc}
sector & waves (coeff.) & levels & $n_{\rm par}$ & $\chi^2$& $\chidof$ \\
  \colrule
  $D$ waves, rest frame (Sec.~\ref{sec:results_dwaves}) & $\TDt$ (3), $\TDh$ (1) & 12 & 4 & $19.50$ & $2.44$ \\
  even parity, $\TSo$--$\TDo$ (Sec.~\ref{sec:results_sd}) & $\alpha$ (3), $\beta$ (1), $h$ (1), $\TDh$ (1) & 33 & 6 & $19.60$ & $0.73$ \\
  even parity, joint (Sec.~\ref{sec:results_sd:joint}) & $\alpha$ (3), $\beta$ (1), $h$ (1), $\TDt$ (3), $\TDh$ (1) & 45 & 9 & $40.83$ & $1.13$ \\
  odd parity, $\SPo$--$\SFh$ (Sec.~\ref{sec:results_pf}) & $\SPo$ (3), $\SFh$ (1) & 29 & 4 & $24.56$ & $0.98$ \\
  \end{tabular}
  \end{ruledtabular}
\end{table*}

\subsection{The $D$ waves from the rest-frame irreps}
\label{sec:results_dwaves}

The coupled $J^P = 1^+$ fit has to include the $\TDt$ and $\TDh$ waves,
since they subduce into every irrep that contains the deuteron block
(Table~\ref{tab:irreps}).  We therefore start from the rest-frame irreps in
which the $D$ waves appear alone or nearly alone: $E_g$ (pure $\TDt$),
$A_{2g}$ (pure $\TDh$), and $T_{2g}$ (both), for the $L \le 2$
truncation of Sec.~\ref{sec:formalism}. The selection is
$E_g[0\text{--}2]$, $A_{2g}[0\text{--}1]$, and $T_{2g}[0\text{--}6]$,
twelve levels in all, listed level by level with the fit in App.~\ref{app:fits}.

This initial constraint of the $\TDt$ and $\TDh$ waves serves two
purposes.  It is a sensitivity test for constraining the kinematically
suppressed waves on a set of levels in which they should be isolated, and
it supplies the $\TDt$ amplitude, which the coupled fit of the upcoming
Sec.~\ref{sec:results_sd} does not constrain, together with an independent
determination of the $\TDh$ coefficient that enters it.

\begin{table*}[t]
  \centering
  \caption{The one family of parametrizations of Eq.~\eqref{eq:kinv_ere}, at every
  parametrization tried, on the same twelve levels and the same
  $N_{\rm bs} = 1000$ bootstrap covariance, so ${\rm dof} = 12 - n_{\rm par}$.
  Each column is one coefficient; a dash means that coefficient is absent
  from that parametrization.  Each row is the best fit of that
  parametrization for
 $\Ktinv$
  (Sec.~\ref{sec:formalism:kmatrix}). Errors are the Hessian ($V_{ij}$)
  errors of each fit.
  ${\rm AIC} = \chi^2 - 2\,{\rm dof}$ and $\Delta$AIC is measured from the
  best row; $*$ marks the adopted fit and $\ddagger$ the parametrizations
  with a spurious pole (see text).
  }
  \label{tab:d23ladder}
  \begin{ruledtabular}
  \input{tables/d23_params}
  \end{ruledtabular}
\end{table*}

Table~\ref{tab:d23ladder} lists every parametrization of Eq.~\eqref{eq:kinv_ere} used in a study of systematic uncertainty in describing these 12 levels.
With one coefficient per wave the fit is poor ($\chidof = 4.6$), since the $E_g$ levels, which are predominantly sensitive to $\TDt$, require energy dependence to describe the observed shifts. Using two coefficients brings the $\chidof$ to $2.8$ and three to $2.4$, with $\Ktinv(\TDt)$ free of zeros across the relevant energy window in both cases.  When a second term is used to describe $\TDh$, both $\TDh$ coefficients run to
values orders of magnitude larger than the other entries of the table,
with even larger errors.  The improvement in $\chi^2$ in these rows comes
from a spurious pole (Sec.~\ref{sec:formalism:kmatrix}),
so we we chose the fit of $\TDh$ with one coefficient as our optimal fit.

\begin{figure}[t]
\includegraphics[width=\columnwidth]{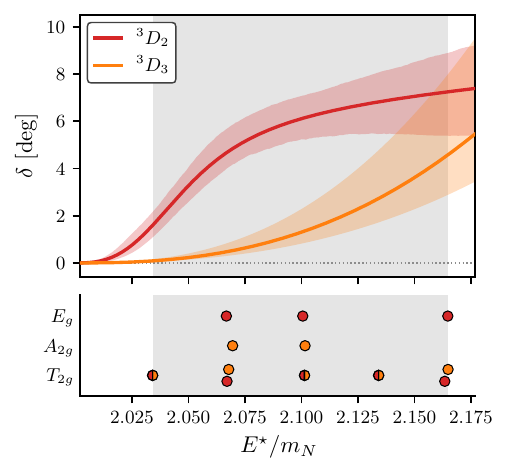}
\caption{\label{fig:d23phases}
The two $D$-wave phase shifts plotted using the central fit and the bands are determined from bootstrap with the middle $68\%$ confidence level shown.
The shaded region shows the fitted energy window.  Both waves stay below $10^\circ$ everywhere the levels constrain them, and $\TDh$ is the weaker of the two over most of the window. }
\end{figure}

\begin{figure}[t]
  \centering
  \includegraphics[width=\columnwidth]{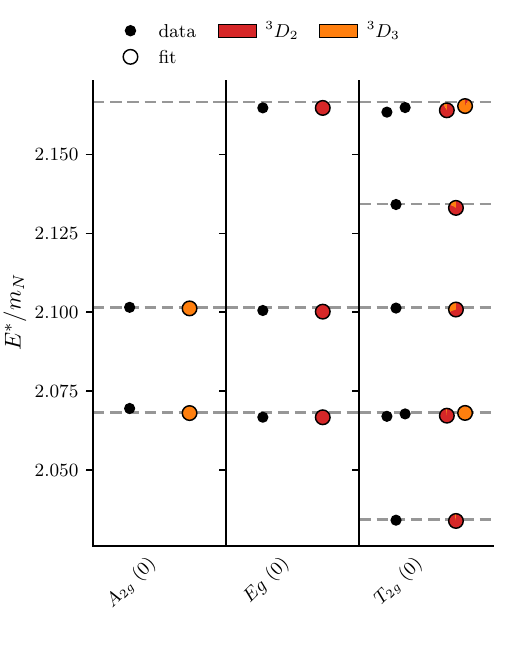}
  \caption{The adopted $D$-wave fit against the twelve levels it uses, in
  the layout of Fig.~\ref{fig:allspectra}: measured levels (black circles)
  and the roots of the two-wave model beside them, each root drawn with its computed wave content (Sec.~\ref{sec:waves}); dashed grey
  lines are the non-interacting energies.  $E_g$ subduces $\TDt$ alone and $A_{2g}$ subduces $\TDh$ alone, while
  $T_{2g}$ contains both.  The vertical range of each panel is set by its own levels, and both
  points are drawn with their $68\%$ error bars. }
  \label{fig:d23shifts}
\end{figure}

The fit denoted with a $^*$ in Table~\ref{tab:d23ladder}, with a $\chi^2 = 19.5$ for $8$ degrees of freedom, is the model used as the central fit that is bootstrapped to produce our statistical uncertainty, resulting in
\begin{align}\label{eq:d23params}
A(\TDt) &= \phantom{-}0.0050^{+(73)}_{-(35)},\nonumber \\
B(\TDt) &= -0.025^{+(27)}_{-(56)},\nonumber \\
C(\TDt) &= \phantom{-}0.119^{+(98)}_{-(48)},\nonumber \\
A(\TDh) &= \phantom{-}0.070^{+(41)}_{-(30)}.
\end{align}
While the $\TDt$ parameters are compatible with 0 at the $1-\sigma$ level, they are determined with a high amount of correlation such that the phase shift itself is well resolved statistically, see Fig.~\ref{fig:d23phases}.
Both waves are weak over the fitted window: $\delta(\TDt)$ runs from
$(1.6^{+0.6}_{-0.5})^\circ$ at the lowest fitted level to
$(7.4^{+1.5}_{-2.0})^\circ$ at the top of the window, and $\delta(\TDh)$ from
$(0.09^{+0.07}_{-0.03})^\circ$ to $(4.9^{+3.1}_{-2.0})^\circ$.  $A(\TDh)$ is
positive in every one of the bootstrap samples.  The fit is compared with the data in
Fig.~\ref{fig:d23shifts} and tabulated level by level in 
App.~\ref{app:fits}; no level deviates by more than $2.6\sigma$.

%% file: tables/d23_params.tex
\begin{tabular}{c c c c c c c r r r r}
&\multicolumn{3}{c}{$\TDt$} & \multicolumn{2}{c}{$\TDh$} & & & & & \\
note& $A$ & $B$ & $C$ & $A$ & $B$ & $n_{\rm par}$ & $\chi^2$ & $\chidof$ & AIC & $\Delta$AIC \\
\cmidrule{1-1}\cmidrule(lr){2-4}\cmidrule(lr){5-6}\cmidrule(lr){7-11}
&$0.0325(43)$ & --- & --- & $0.081(34)$ & --- & 2 & $46.10$ & $4.61$ & $+26.10$ & $+27.96$ \\
$^{\ddagger}$&$0.0318(68)$ & --- & --- & $62.5 \pm 1.2\times10^{4}$ & $-90.8 \pm 1.8\times10^{4}$ & 3 & $43.19$ & $4.80$ & $+25.19$ & $+27.05$ \\
&$-0.0047(21)$ & $0.0568(81)$ & --- & $0.079(32)$ & --- & 3 & $25.42$ & $2.82$ & $+7.42$ & $+9.28$ \\
$^{\ddagger}$&$-0.0045(27)$ & $0.055(12)$ & --- & $62.5 \pm 9.9\times10^{3}$ & $-90.9 \pm 1.4\times10^{4}$ & 4 & $22.09$ & $2.76$ & $+6.09$ & $+7.95$ \\
$^{*}$&$0.0050(65)$ & $-0.025(39)$ & $0.119(54)$ & $0.070(27)$ & --- & 4& $19.50$ & $2.44$ & $+3.50$ & $+5.36$ \\
$^{\ddagger}$&$0.013(12)$ & $-0.093(74)$ & $0.26(12)$ & $ 4 \pm 48$ & $-6 \pm 71$ & 5 & $12.14$ & $1.73$ & $-1.86$ & $+0.00$ \\
\end{tabular}

%% file: sections/results_sd.tex
\subsection{Even parity: the coupled \texorpdfstring{$\TSo$--$\TDo$}{3S1-3D1} block}
\label{sec:results_sd}

\subsubsection{Level selection}
\label{sec:results_sd:selection}

The $J^P = 1^+$ block is constrained by the rest-frame $T_{1g}$ levels
together with the moving-frame $A_2$, $E$, $B_1$, and $B_2$ levels that
subduce $\TSo$--$\TDo$ (Table~\ref{tab:irreps}).  We built the selection in
two steps.  A first fit of the coupled block together with $\TDh$ to $17$
levels, the six $T_{1g}$ levels and the eleven moving-frame levels closest
to threshold ($A_2[0,1]$ and $E[0,1]$ at $\Psq = 1$; $A_2[0]$, $B_1[0]$ and
$B_2[0]$ at $\Psq = 2$; $A_2[0]$ and $E[0]$ at $\Psq = 3$ and at
$\Psq = 4$), were used to predict, at fixed parameters and with no refit,
every remaining moving-frame level of those irreps up to the second
non-interacting shell. Of $31$ candidates, $27$ are reproduced within
$2.2\sigma$ of their statistical error without any adjustment.  The four
that are not sit at the boundary of the second shell, more than $100\sigma$
from the nearest predicted root, and are expected to require $\TDt$ or $G$ waves that are
absent from the model, so that they are excluded.  The selection is therefore
$T_{1g}[0\text{--}5]$ plus those $27$ moving-frame levels, $33$ in total,
listed level by level with the fit results given in App.~\ref{app:fits}.

\subsubsection{Fit and parametrization variations}
\label{sec:results_sd:sector}

\begin{table*}[t]
  \centering
  \caption{Parametrization variations for the $33$-level even-parity
  selection, laid out as Table~\ref{tab:d23ladder}.  Each column is one
  coefficient of Eq.~\eqref{eq:kinv_ere} for the eigenchannels $\alpha$
  ($\TSo$-like) and $\beta$ ($\TDo$-like) of Eq.~\eqref{eq:bbblock} and for
  $\TDh$, or of the mixing angle
  $\epsone = h\,\psq + h_2\,p^{*4}$; a dash means that coefficient is absent
  from the fit.  Every row is fitted to the same levels with the same
  $N_{\rm bs} = 1000$ bootstrap covariance, ${\rm dof} = 33 - n_{\rm par}$
  with $n_{\rm par}$ the number of coefficients in the row,
  and $\Delta$AIC is measured from the adopted fit ($*$).  Errors are the
  Hessian errors of each fit.  $\ddagger$ marks a fit
  with a spurious pole inside the fitted window
  (Sec.~\ref{sec:formalism:kmatrix}).  The last row is a structural
  check with the mixing switched off.  A fourth $\alpha$
  coefficient, on which $\chi^2$ does not depend, removing
  $\TDh$, which leaves its levels undescribed ($\chidof = 86$), and adding
  $\TDt$ as a fourth wave, whose
  coefficients run to the parameter bounds with $\dchisq = 0.00$, are not listed. 
  }
  \label{tab:sdvladder}
  \footnotesize
  \setlength{\tabcolsep}{2pt}
  \begin{ruledtabular}
  \input{tables/sd_vladder_coeffs}
  \end{ruledtabular}
\end{table*}

\begin{figure*}[t]
  \centering  \includegraphics[width=\textwidth]{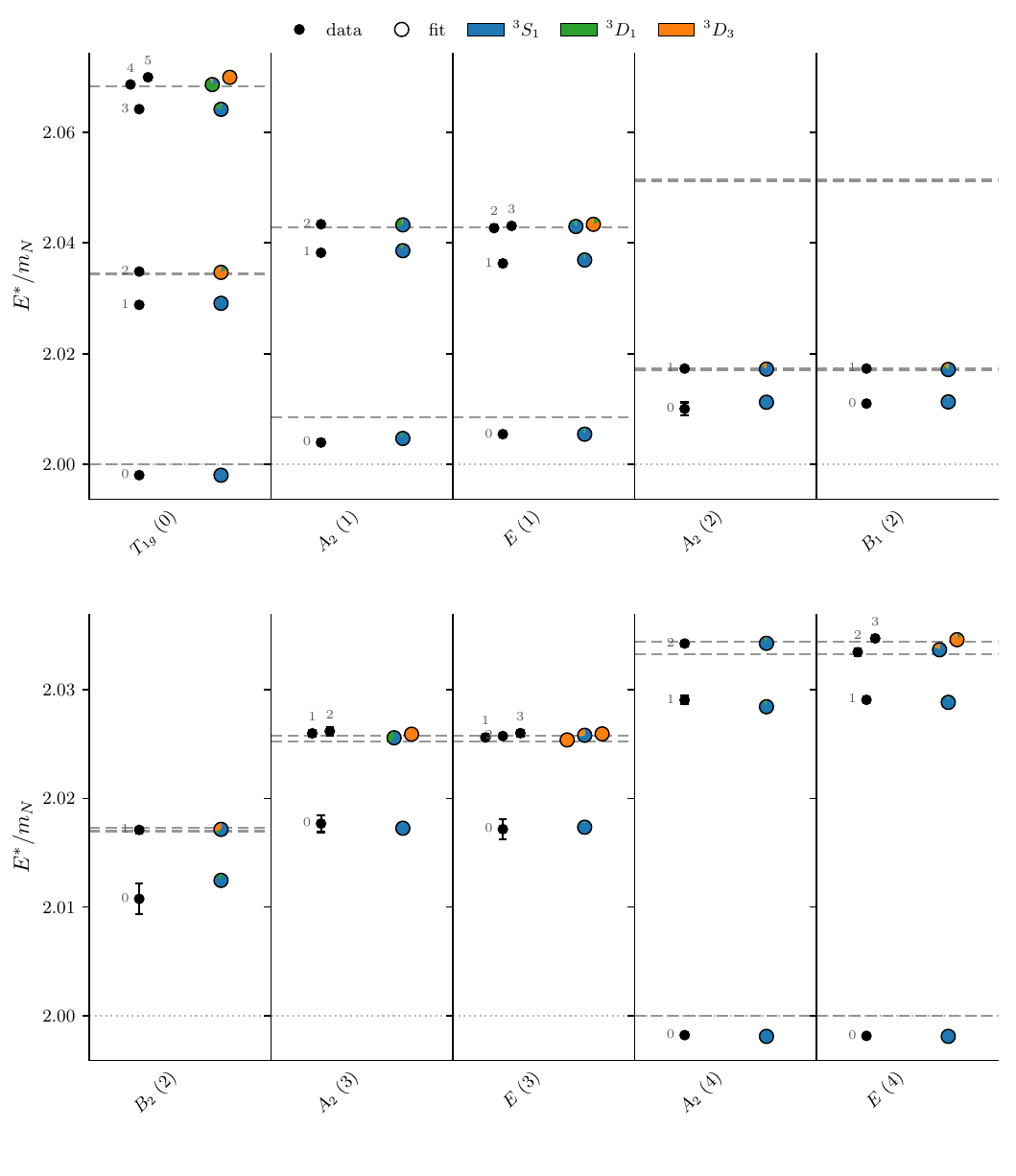}
  \caption{The adopted $33$-level even-parity fit against the data, in the
  layout of Fig.~\ref{fig:allspectra}: measured levels (black circles) and
  the roots of the model drawn with its computed wave content (Sec.~\ref{sec:waves}); dashed grey lines are the
  non-interacting energies.  Each panel is framed on its own levels, and
  both points carry their $68\%$ error bars.
  }
  \label{fig:sdwaveenergies}
\end{figure*}

In Table~\ref{tab:sdvladder} we list the various parameterizations of Eq.~\eqref{eq:kinv_ere} used to analyze the $33$ levels. The adopted fit has six parameters: three coefficients for the $\alpha$ eigenchannel, one for the $\beta$ eigenchannel, the linear mixing slope $h$ of Eq.~\eqref{eq:thetalinear}, and one coefficient for $\TDh$, resulting in
\begin{equation}
  \chi^2 = 19.60 \quad \text{for} \quad 27~\text{dof}
  \qquad (\chidof = 0.73) ,
\end{equation}
with every level matched to a root.  Table~\ref{tab:sdparams} lists the
parameters with their boostrap intervals, and
Fig.~\ref{fig:sdwaveenergies} shows the fit against the data.

\begin{table}[t]
\caption{\label{tab:sdparams}
Parameters of the adopted $33$-level even-parity fit: the best fit with the distances to the $16$th and $84$th percentiles of the $N_{\rm bs} = 1000$ bootstrap, $x^{+(p_{84}-x)}_{-(x-p_{16})}$, given as $x\,(\sigma)$ where the two halves agree to $15\%$.  The coefficients are those of Eq.~\eqref{eq:kinv_ere}; $h$ is the mixing slope of Eq.~\eqref{eq:thetalinear} with $\psq$ divided by $\mN^2$.  The $\TDh$ coefficient is determined by this selection predominantly through the rest-frame $T_{1g}$ irrep alone and differs in sign from the rest-frame $D$-wave fit of Sec.~\ref{sec:results_dwaves}; see the text.}
\begin{ruledtabular}
\begin{tabular}{rl}
parameter & best fit \\
\colrule
$A(\alpha)$  & $\phantom{-}0.0439^{+(67)}_{-(39)}$ \\
$B(\alpha)$  & $\phantom{-}0.64^{+(08)}_{-(12)}$ \\
$C(\alpha)$  & $\phantom{-}2.84^{+(82)}_{-(56)}$ \\
$A(\beta)$   & $-0.017^{+(09)}_{-(84)}$ \\
$h$          & $\phantom{-}7.6\,(1.8)$ \\
$A(\TDh)$    & $-0.0054^{+(05)}_{-(25)}$ \\
\end{tabular}
\end{ruledtabular}
\end{table}

The $\alpha$ expansion requires three coefficients: with two, $\chi^2$ increases by $21.4$, while a fourth leaves $\chi^2$ unchanged to five digits and is disfavoured by $\Delta{\rm AIC} = +2.0$.
Within this selection only moving-frame levels can be affected by $\TDt$, though none of them are $\TDt$-dominated, and so the $\chi^2$ function is not very sensitive to this wave.  Adding $\TDt$ as a fourth wave does not constrain it: a free $\TDt$ either decouples ($\dchisq = 0.00$, with its coefficients on the parameter bounds) or, with three coefficients, develops a spurious pole at $\psq \approx 0.04 m_N^2$ ($\chi^2 = 15.9$, disfavored with an increase of AIC by $+2.3$).  The $\TDt$ amplitude is taken from Sec.~\ref{sec:results_dwaves}.
Removing $\TDh$ from the basis leaves the levels that have their largest contribution from this wave undescribed by the model ($\chidof = 86$), and removing the mixing raises $\chi^2$ by $16.8$. 

A second $\TDh$ coefficient only lowers $\chi^2$ by $0.02$ and is therefore discarded.
A second $\beta$ coefficient lowers $\chi^2$ by $3.33$ and is preferred by
the AIC by $1.33$, but the improvement comes from a spurious pole, a
$\delta = 90^\circ$ crossing of the $D$-like eigenphase at $\psq = 0.0103m_N^2$,
inside the window and below $27$ of the $33$ levels; every other row with a
second $\beta$ coefficient behaves the same way.  These rows are flagged
and not adopted.  Between the adopted fit and the flagged variant $h$ moves
by $0.5$, a quarter of its statistical error.

There is a tension between the two determinations of the $\TDh$
coefficient.  The value of Table~\ref{tab:sdparams} is small and negative,
whereas the rest-frame $D$-wave fit gives $A(\TDh) = +0.070$: this
selection sees $\TDh$ only through two $T_{1g}$ levels, while the $A_{2g}$
levels that only depend on this partial-wave (with our $L\leq2$ truncation) are constrained in the twelve-level selection.  Fixing $\TDt$ and $\TDh$
at the values of the $D$-wave fit, on the same $33$ levels, raises
$\chi^2$ from $19.6$ to $48.1$ without a global fit and to $28.1$ for $24$ degrees of freedom with the coupled block combined fit, while fixing $\TDt$ gives $19.2$.  Fitting the two selections together (Sec.~\ref{sec:results_sd:joint})
settles the sign, which is also observed by the wave assignment difference in certain levels of $T_{1g}$ for both fits. The mixing slope is not affected, since $A(\TDh)$ is
uncorrelated with $h$ and with the $\alpha$ coefficients.

\subsubsection{The mixing angle}
\label{sec:results_sd:mixing}

\begin{figure*}[t]
  \centering  \includegraphics[width=\textwidth]{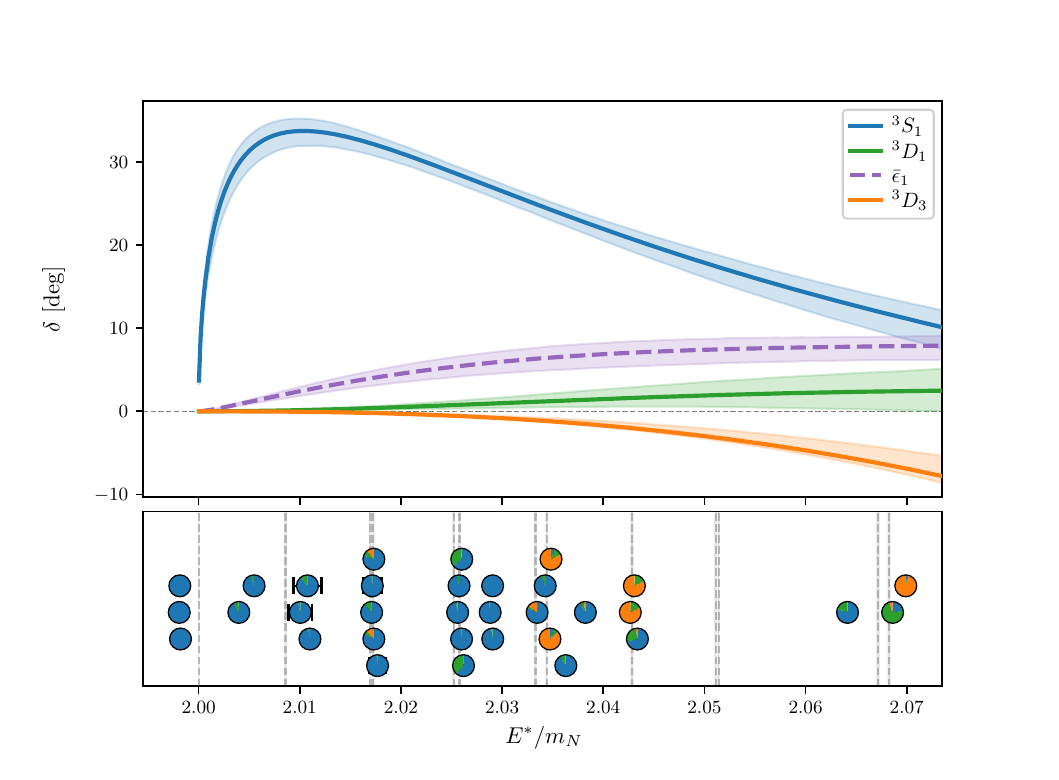}
  \caption{Phase shifts of the adopted $33$-level even-parity fit in the
  Stapp (nuclear-bar) convention: $\bar\delta(\TSo)$, $\bar\delta(\TDo)$,
  $\epsbar$ and $\TDh$.  Bands are pointwise $68\%$ intervals, converted from the Blatt--Biedenharn basis
  per sample.  The lower panel places the $33$ fitted levels on the same energy
  axis, each drawn with its computed wave content (Sec.~\ref{sec:waves}),
  coloured with the same key as the curves; dashed vertical lines are the
  non-interacting energies.  The Blatt--Biedenharn version of the coupled
  block is shown in Fig.~\ref{fig:bbvsbar}.
  }
  \label{fig:sdphases}
\end{figure*}

We determine the Blatt--Biedenharn slope to be
\begin{equation}
  h = 7.6\,(1.8) ,
  \label{eq:eps0}
\end{equation}
nonzero at $4\sigma$ of its bootstrap width.
An analysis without this mixing parameter raises $\chi^2$ by $16.8$ on the same $33$ levels
(Table~\ref{tab:sdvladder}).  Across the fit window the Blatt--Biedenharn
angle runs to $\epsone \approx 33^\circ$, while the Stapp angle saturates
near $\epsbar \approx 8^\circ$; the difference is the kinematic suppression of Eq.~\eqref{eq:mixconv}.  Figure~\ref{fig:sdphases} shows the nuclear-bar phases with
bootstrap bands and in Appendix~\ref{app:mixing}, we display
the same fit in the Blatt--Biedenharn basis.

The energy dependence of the angle is constrained more by the linear form
of Eq.~\eqref{eq:thetalinear} than by the data.  Adding a $p^{*4}$ term
lowers $\chi^2$ by $1.31$ for one parameter and is disfavoured by
$\Delta{\rm AIC} = +0.7$ (Table~\ref{tab:sdvladder}), so we do not adopt
it.  The two forms agree below $\psq \approx 0.02 m_N^2$ and differ in the upper
half of the window, so the size of the mixing near threshold is determined by the data while
its value at the top of the window depends on the form assumed.  With the
quadratic form, switching the mixing off raises $\chi^2$ by $18.1$.

The magnitude of $h$ is stable under the parametrization variations of Table~\ref{tab:sdvladder} and under changes of the level selection: an energy cutoff at $\Ecm/\mN < 2.06$, dropping the $\Psq = 4$ frame, or an alternative determination of the spectrum moves it by at most $1.0$, about half of its statistical error.
The joint fit presented below in Sec.~\ref{sec:results_sd:joint} gives $h = 7.4\,(1.7)$, also consistent with this value.
The first non-zero value of this mixing was reported in Ref.~\cite{Green:2022rjj} at another SU(3) flavor symmetric point with $\mpi=\mK\approx420$~MeV.
We discuss $h$ further in Secs.~\ref{sec:discussion:signcaveat} and \ref{sec:discussion:syst}.

\subsubsection{The deuteron channel: a virtual state}
\label{sec:results_sd:pole}

\begin{figure}[t]
  \centering
  \includegraphics[width=\columnwidth]{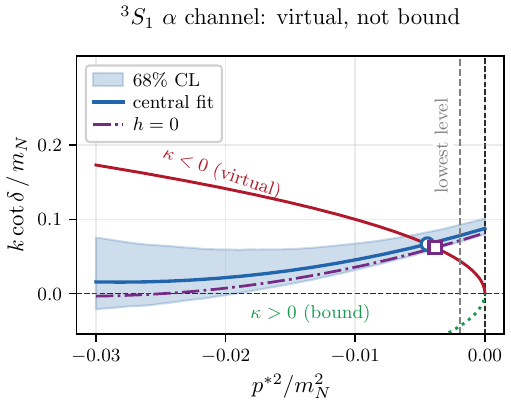}
  \caption{Pole search in the $\alpha$ ($\TSo$-like) eigenchannel.
  $p^{*}\cot\delta_{1\alpha}$ crosses the curve $-\kappa$ once on its $\kappa<0$ branch, giving a virtual
  state, and never approaches the $\kappa>0$ branch, indicating no bound state. }
  \label{fig:pole}
\end{figure}

The coupling to the closed $D$-wave channel is an additional source of attraction in the $NN$ system, and one may ask whether it changes the conclusion of Ref.~\cite{BaryonScattering:2025ziz} that the deuteron channel does not bind.
\andre{The $D$-wave} does not enter the pole condition directly.  Equation~\eqref{eq:bbblock} is a rotation of a
diagonal matrix with $\det O = 1$, so the determinant that fixes the poles
of the amplitude factorizes into the two eigenchannels,
\begin{equation}
  \det t^{-1} \;\propto\; p^{*4}\,\bigl(\Ktinv_\alpha - i p^{*}\bigr)
  \bigl(\Ktinv_\beta / p^{*4} - i p^{*}\bigr) ,
  \label{eq:polefactorize}
\end{equation}
and the mixing angle drops out of the pole condition identically.  It
affects the pole only through the fitted eigenphase $\Ktinv_\alpha$.

Continuing $\pst \to i\kappa$, a pole requires
$\Ktinv_\alpha = -\kappa$, with $\kappa>0$ a bound state and $\kappa<0$ a virtual state.
Figure~\ref{fig:pole} shows that the fitted $\alpha$ eigenchannel crosses the 
$\kappa <0$ branch once and never approaches $\kappa>0$ branch.  The bootstrap results provide 
\begin{equation}
  \Ecm - 2\mN = -7.5\,^{+(1.6)}_{-(2.2)}~\text{MeV} , \qquad
  \kappa = -111\,^{+(12)}_{-(15)}~\text{MeV} ,
\end{equation}
with $0$ samples producing a bound state. With the scattering length defined by $p^* \cot \delta_{1\alpha} \rightarrow -1/a$ as $p^*\rightarrow0$, so that $a <0$ for a virtual state, where we find
\begin{align}
  a(\TSo)   &= -1.35\,^{+(0.15)}_{-(0.17)}~\text{fm} , \nonumber \\
  1/a(\TSo) &= -0.74\,^{+(0.08)}_{-(0.09)}~\text{fm}^{-1} .
\end{align}
The pole sits at $9\%$ of the radius of convergence of the effective-range
expansion set by one-pion exchange (Sec.~\ref{sec:discussion:syst}) and
just below the lowest fitted level, so the extrapolation is short.  With the mixing switched off the virtual
state moves to $-6.2$~MeV, so the coupling adds attraction through the
refit of $\Ktinv_\alpha$ but not nearly enough to bind.  The deuteron
channel at the SU(3) point is unbound and has a virtual state, in agreement
with Ref.~\cite{BaryonScattering:2025ziz}, now with the $\TSo$--$\TDo$ coupling
included.

In units of the nucleon mass our scattering length is
$a(\TSo)\,\mN = -11.1\,^{+(1.2)}_{-(1.4)}$.  Reference~\cite{BaryonScattering:2025ziz}
finds $a(\TSo)\,\mpi = -5.06\,(63)$ at $\mathcal{O}(p^{*2})$ and $-5.10\,(68)$ at
$\mathcal{O}(p^{*4})$ in the effective-range expansion, which with
$\mN/\mpi = 2.2608\,(15)$ on this ensemble gives $a(\TSo)\,\mN = -11.4\,(1.4)$
and $-11.5\,(1.5)$, in agreement with the present value. 
We therefore conclude that the irrep-averaging approach of
Ref.~\cite{BaryonScattering:2025ziz} to suppress the $\TSo$--$\TDo$ mixing is a
good approximation for the $\alpha$ wave within the present statistical
error.

\subsubsection{Fitting all levels at once}
\label{sec:results_sd:joint}

\begin{figure*}[t]
  \centering
  \includegraphics[width=\textwidth]{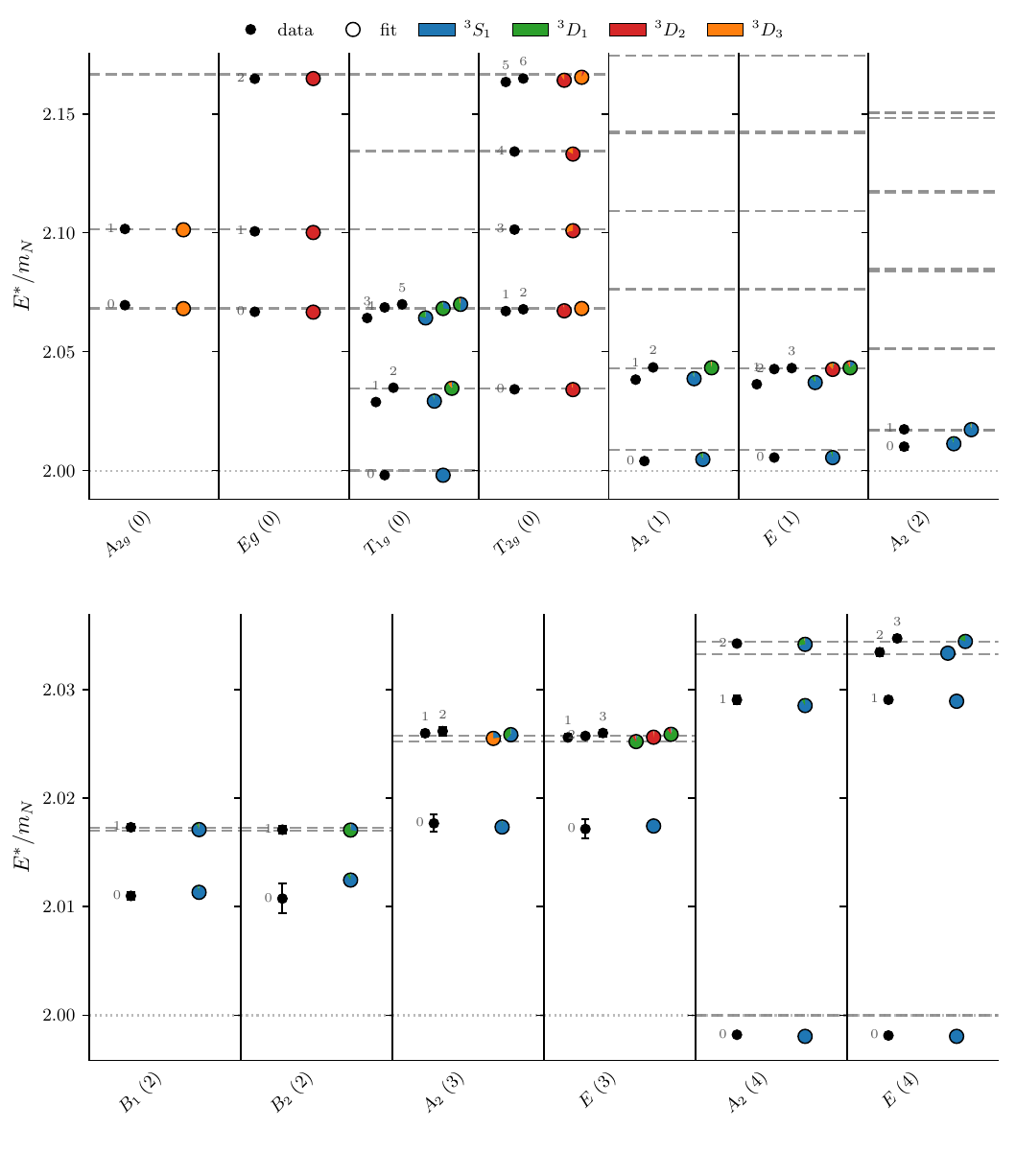}  \caption{The joint even-parity fit against the $45$ levels it uses, drawn
  as Fig.~\ref{fig:sdwaveenergies}; here all four waves, $\TDt$ included,
  enter the quantization condition.
  }
  \label{fig:jointlevels}
\end{figure*}

\begin{figure*}[t]
  \centering
  \includegraphics[width=\textwidth]{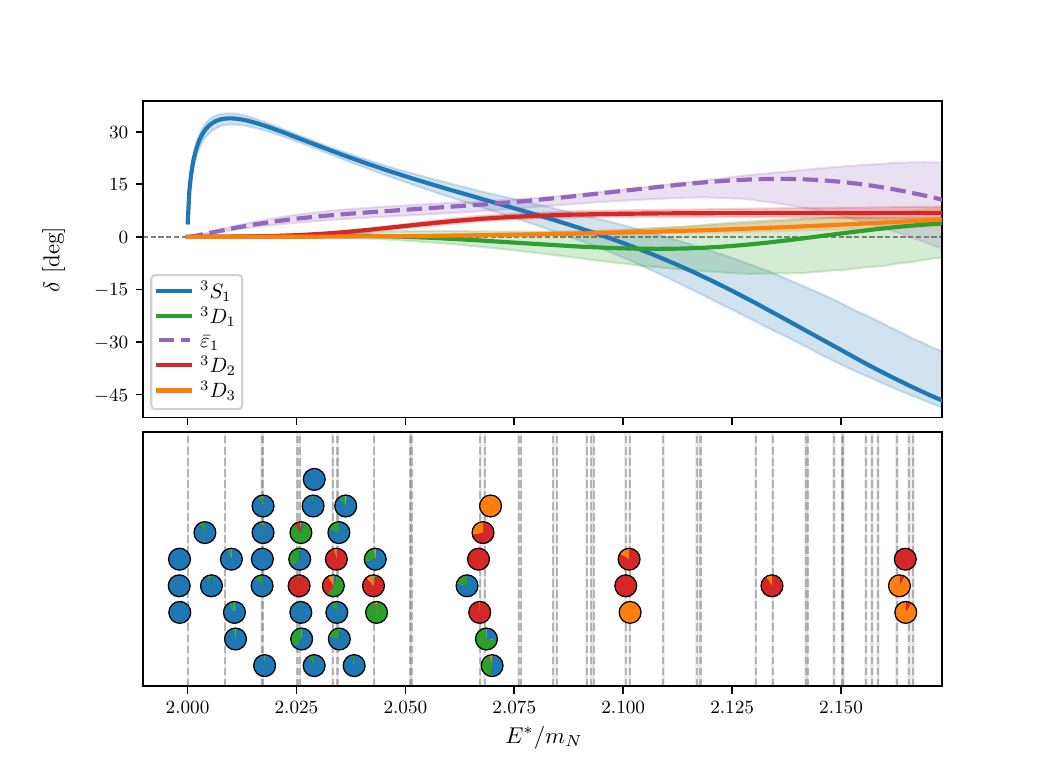}  \caption{Phase shifts of the joint fit, drawn as Fig.~\ref{fig:sdphases}
  and now including $\TDt$; the lower panel places all $45$ fitted levels
  on the energy axis.  The
  coupled block is constrained only up to $\Ecm/\mN = 2.073$, the top of the
  $33$-level selection; above that its curves are extrapolation.}
  \label{fig:jointphases}
\end{figure*}

The $33$ levels constrain the coupled block and the twelve rest-frame
levels constrain the $D$ waves.  As a check, we also fit all four waves to
the union of the two selections, $45$ levels, with the same parametrizations
as the adopted fits and nine parameters.  The fit gives
\begin{equation}
  \chi^2 = 40.83 \quad \text{for} \quad 36~\text{dof}
  \qquad (\chidof = 1.13) ,
\end{equation}
with every level matched to a root; Table~\ref{tab:jointparams} lists the
parameters, Fig.~\ref{fig:jointlevels} shows the fit against all $45$
levels and Fig.~\ref{fig:jointphases} its phase shifts.  The joint fit settles the sign of $\TDh$, giving
$A(\TDh) = 0.073\,^{+(0.045)}_{-(0.029)}$ as in the rest-frame $D$-wave fit and
positive in every one of the $1000$ bootstrap samples, while the coupled
block remains at the $33$-level values, $h = 7.4\,(1.7)$ against
$7.6\,(1.8)$, and the $\TDt$ coefficients agree with the twelve-level fit
within errors.  We quote the sector fits, in which each wave is determined
on the levels that contain it.  Because of the internal tension between the
fits, one should be careful about over-interpreting the value of $A(\TDh)$.
This does not affect the deuteron channel, which is stable under the fit
variations, and the $\TDh$ wave is included to account for the
partial-wave mixing.

\begin{table}[t]
  \centering
  \caption{Parameters of the joint $45$-level even-parity fit, in the
  notation of Table~\ref{tab:sdparams}: the best fit with the
  $N_{\rm bs} = 1000$ bootstrap percentile distances.
  } 
  \label{tab:jointparams}
  \begin{ruledtabular}
  \input{tables/joint_params}
  \end{ruledtabular}
\end{table}

%% file: tables/sd_vladder_coeffs.tex
\begin{tabular}{c ccc cc cc cc r r r}
&\multicolumn{3}{c}{$\alpha$} & \multicolumn{2}{c}{$\beta$} & \multicolumn{2}{c}{mixing} & \multicolumn{2}{c}{$\TDh$} &  & & \\
note &$A$ & $B$ & $C$ & $A$ & $B$ & $h$ & $h_2$ & $A$ & $B$ & $\chi^2$ & $\chidof$ & $\Delta$AIC \\
\cmidrule{1-1}\cmidrule(lr){2-4}\cmidrule(lr){5-6}\cmidrule(lr){7-8}\cmidrule(lr){9-10}\cmidrule(lr){11-13}
&$0.250(12)$ & --- & --- & $-0.0080(25)$ & --- & $15.6(33)$ & --- & $-0.00336(34)$ & --- & $303.39$ & $10.46$ & $+279.8$ \\
&$0.0412(46)$ & $1.070(52)$ & --- & $-0.022(22)$ & --- & $7.4(19)$ & --- & $-0.0058(11)$ & --- & $41.04$ & $1.47$ & $+19.44$ \\
$^*$&$0.0439(53)$ & $0.64(11)$ & $2.84(71)$ & $-0.017(14)$ & --- & $7.6(19)$ & --- & $-0.00540(97)$ & --- & $19.60$ & $0.73$ & $+0.00$ \\
\colrule
$^{\ddagger}$&$0.0449(56)$ & $0.64(12)$ & $2.83(72)$ & $0.0035(24)$ & $-0.086(58)$ & $8.0(20)$ & --- & $-0.00535(94)$ & --- & $16.27$ & $0.63$ & $-1.33$ \\
&$0.0436(55)$ & $0.65(12)$ & $2.82(72)$ & $-0.017(14)$ & --- & $7.6(19)$ & --- & $-0.0063(57)$ & $0.003(20)$ & $19.58$ & $0.75$ & $+1.98$ \\
$^{\ddagger}$&$0.0440(57)$ & $0.64(12)$ & $2.86(73)$ & $0.0002(91)$ & $-0.058(33)$ & $7.5(19)$ & --- & $-0.009(10)$ & $0.013(36)$ & $18.70$ & $0.75$ & $+3.11$ \\
&
$0.0441(54)$ & $0.64(12)$ & $2.88(72)$ & $-0.016(13)$ & --- & $12.1(45)$ & $-154(140)$ & $-0.0055(11)$ & --- & $18.29$ & $0.70$ & $+0.69$ \\
\colrule
&$0.0408(49)$ & $0.68(11)$ & $2.74(70)$ & $-0.019(19)$ & --- & --- & --- & $-0.0059(12)$ & --- & $36.38$ & $1.30$ & $+14.78$ \\
\end{tabular}

%% file: tables/joint_params.tex
\begin{tabular}{lr}
parameter & best fit \\
\colrule
$A(\alpha)$ & $0.0420^{+(0.0059)}_{-(0.0034)}$ \\
$B(\alpha)$ & $0.68^{+(0.08)}_{-(0.12)}$ \\
$C(\alpha)$ & $2.91^{+(0.77)}_{-(0.55)}$ \\
$A(\beta)$ & $-0.0057^{+(0.0005)}_{-(0.0014)}$ \\
$h$ & $7.4\,(1.7)$ \\
$A(\TDt)$ & $0.0100^{+(0.0067)}_{-(0.0029)}$ \\
$B(\TDt)$ & $-0.057^{+(0.024)}_{-(0.046)}$ \\
$C(\TDt)$ & $0.161^{+(0.083)}_{-(0.047)}$ \\
$A(\TDh)$ & $0.073^{+(0.045)}_{-(0.029)}$ \\
\end{tabular}

%% file: sections/results_pf.tex
\subsection{Odd parity: \texorpdfstring{$\SPo$ and $\SFh$}{1P1 and 1F3}}
\label{sec:results_pf}

\subsubsection{Level selection}
\label{sec:results_pf:levels}

The odd-parity sector is spin-singlet, so $\SPo$ and $\SFh$ do not mix in
infinite volume and are coupled only through the irreps that contain both;
the irreps in which $\SFh$ appears alone, $A_{2u}$ and $T_{2u}$ at rest and
$B_1$ at $\Psq = 1$, give a direct handle on the $F$ wave
(Table~\ref{tab:irreps}).  Both sectors appear in every moving-frame irrep
except $A_2$ at $\Psq = 1$ and $4$ (Appendix~\ref{app:irreps}).

The selection is listed level by level in Table~\ref{tab:levpf}.  It was
built with the one-coefficient $\SPo$ fit of Table~\ref{tab:pfladder}.  Eight
rest-frame levels are uniquely matched to a root of the $L \le 3$
quantization condition.  Of the $172$ moving-frame levels only ten are
uniquely identified with an odd-parity root at better than $3\sigma$; the
rest sit in near-degenerate clusters with fewer odd-parity roots than levels, or belong to the even-parity sector. 
Five cluster levels are promoted by comparing each level's
distance to the nearest odd-parity root with its distance to the nearest
even-parity root predicted from Secs.~\ref{sec:results_dwaves} and
\ref{sec:results_sd}; they are reproduced by the fit within $2\sigma$.
Three
rules then fix the adopted selection.  No level is used above an
odd-parity root that has no measured level, which removes $E[14]$ at
$\Psq = 4$ and $A_1[12]$ at $\Psq = 2$.  No level is skipped: every level
that the three-coefficient fit reproduces within $3\sigma$ with no
even-parity root within $3\sigma$, and whose root no fitted level already
takes, is used, which adds eight levels, $E[4]$ and $A_1[2]$ at
$\Psq = 1$, $A_1[0]$, $A_1[3]$ and $B_2[2]$ at $\Psq = 2$, $A_1[2]$ at
$\Psq = 3$, and $E[4]$ and $E[11]$ at $\Psq = 4$.  The five levels in which $\SFh$ appears
alone, $A_{2u}[0]$ and $T_{2u}[0,1]$ at rest and $B_1[0]$ and $B_1[4]$ at
$\Psq = 1$, contain no $\SPo$; they are among the $23$ and are kept so that the fit tests the $F$
wave (Sec.~\ref{sec:results_pf:central}).
The adopted selection has $29$ levels, $8$ at rest and $21$ in moving
frames.  No level is used in both sectors.

The selection was tested after the fact, with no
refit.  The roots of the adopted odd-parity fit
(Sec.~\ref{sec:results_pf:central}) and of the $45$-level even-parity fit
of Sec.~\ref{sec:results_sd}, both at their final parameters, are compared with every measured level of the $18$ spectra that can hold odd parity.
Of these $182$ levels, $28$ lie within $3\sigma$ of their own error of an
odd-parity root only, $73$ of an even-parity root only, $62$ of a root of
each sector, and $19$ of neither.  The $62$ doubly matched levels are why
so few moving-frame levels enter the fit: where the two sectors each place a
root within the error of the same level, its parity cannot be read off the
energy, and the level is used in neither fit.  

Fifteen of the $19$
unmatched levels are among the three highest of their spectrum, where the
$D$- and $F$-wave amplitudes are least constrained and $L \ge 4$ waves are
absent from both models; the one at rest is the $\SHf$ candidate
$T_{1u}[4]$ (Sec.~\ref{sec:results_pf:hwave}).  

All $29$
fitted levels are within $2.6\sigma$ of an odd-parity root, and $25$ of
them have no even-parity root within $3\sigma$.  The other four have one.
For $A_1[0]$ at $\Psq = 3$ a
near-degenerate pair of levels faces one root of each sector, so either
member can be the odd-parity level. For $E[13]$ at $\Psq = 1$ the roots of the two sectors coincide within the
error of a single level. Finally, $B_1[0]$ and $B_1[4]$ at $\Psq = 1$ are
$\SFh$-only levels whose even-parity roots lie $1.1\sigma$ and $2.2\sigma$
away.  

The eight levels added by the
no-skipping rule are those the fit predicts: seven of them matched only at
$3.3$--$5.1\sigma$ in the one-coefficient fit and were excluded for that
reason, and the eighth shared its root with a neighbour there; the energy
dependence of the three-coefficient $\SPo$, fitted to the $17$ levels
without them, reproduced all eight within $2.6\sigma$.

\subsubsection{Fit and parametrization variations}
\label{sec:results_pf:central}

Table~\ref{tab:pfladder} lists the parametrizations of Eq.~\eqref{eq:kinv_ere}
tried on the $29$ levels.  $\SFh$ has one coefficient throughout, since
the spectrum is insensitive to it for any value of its coefficient, so the
comparison is over the $\SPo$ parametrization alone.  One $\SPo$ coefficient gives $\chidof = 3.3$, two give $1.9$, and three
give $0.98$ at the AIC minimum, with a
fourth coefficient leaving $\chi^2$ unchanged. The adopted fit gives
\begin{equation}
  \chi^2 = 24.56 \ \text{for}\ 25~\text{dof} \qquad (\chidof = 0.98) ,
\end{equation}
with no level further than $2.6\sigma$ from its root.
Table~\ref{tab:pfparams} lists the parameters with their bootstrap errors.  The
bootstrap widths agree with the Hessian estimate to $10\%$ on all three
$\SPo$ coefficients.

\begin{table}[t]
  \centering
  \caption{Parametrization variations for the odd-parity sector.  It is a
  $\SPo$ variation: $\SFh$ is not resolved by the spectrum for any value of
  its coefficient (see text), so every row has exactly one
  $\SFh$ coefficient and the label names the number of $\SPo$ coefficients
  in Eq.~\eqref{eq:kinv_ere}, with ${\rm dof} = 29 - n_{\rm par}$.  Every row is a
  refit of the same $29$ levels (Table~\ref{tab:levpf});
  $^{\dagger}$ marks the adopted fit. }
  \label{tab:pfladder}
  \setlength{\tabcolsep}{3pt}
  \begin{ruledtabular}
  \input{tables/pf_ladder}
  \end{ruledtabular}
\end{table}

\begin{table}[t]
\caption{\label{tab:pfparams}
Parameters of the adopted $29$-level odd-parity fit, in the notation of Eq.~\eqref{eq:kinv_ere} and units of $\mN$: the best fit with the distances to the $16$th and $84$th percentiles of the $N_{\rm bs} = 1000$ bootstrap, as in Table~\ref{tab:sdparams}.  The bootstrap median differs from the best fit by $0.5\sigma$ for the $\SPo$ coefficients, which with correlations this strong reflects the skew of the bootstrap distribution.  No value is given for $\SFh$: it is not resolved by the data, $416$ of the $1000$ samples terminating on the parameter bound (see text).}
\begin{ruledtabular}
\begin{tabular}{rccc}
parameter& $A(\SPo)$& $B(\SPo)$ & $C(\SPo)$\\
\hline
best fit& $-0.0071^{+(05)}_{-(18)}$& $-0.071^{+(11)}_{-(04)}$& $0.077^{+(06)}_{-(19)}$
\end{tabular}
\end{ruledtabular}
\end{table}

\begin{figure}[t]
  \centering  \includegraphics[width=\columnwidth]{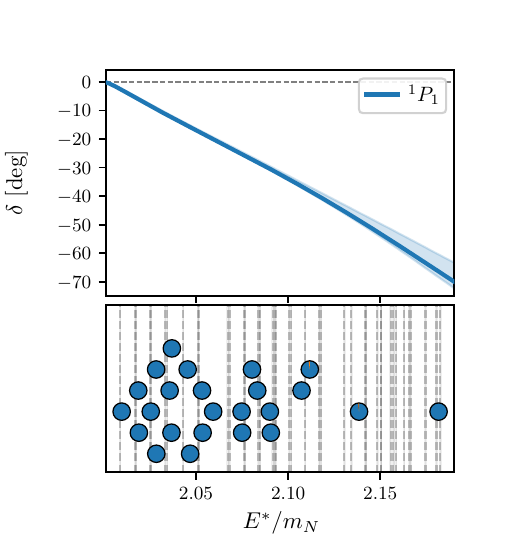}
  \caption{The adopted $\SPo$ phase shift.  The band is the pointwise
  $68\%$ interval, with the three coefficients of
  Table~\ref{tab:pfparams}.  The lower panel places the fitted levels that
  contain $\SPo$ on the same energy axis, each drawn as a pie of its wave
  content (Sec.~\ref{sec:waves}).  Dashed vertical lines in the lower panel are the
  non-interacting energies.  The $\SFh$ curve and the five $\SFh$-only
  levels are not drawn: the wave is not resolved by the data (see text).}
  \label{fig:pwave}
\end{figure}

Figure~\ref{fig:pwave} shows the phase shift with the $68\%$ uncertainty from the bootstrap samples.  The
$P$ wave is repulsive across the whole window, reaching
\begin{equation}
  \delta(\SPo) = (-66.4^{+(6.0)}_{-(2.1)})^\circ
\end{equation}
at the highest fitted level, $\Ecm/\mN = 2.182$ and $(-2.8^{+(0.4)}_{-(0.1)})^\circ$
at the lowest, $\Ecm/\mN = 2.010$.

We attempted to fit the $\SFh$ wave alongside $\SPo$.  It is included in
every fit of this sector, since it shares most of its irreps with $\SPo$,
but it is consistent with zero within the precision of the data, even though
the five levels in which it appears are fitted.  Its coefficient is a flat
direction of $\chi^2$.  Profiling on the previous $23$-level selection in
$u = 1/A(\SFh)$ with the $\SPo$ coefficients refit at every $u$, the
decoupled $F$ wave ($u = 0$) lies only $\dchisq = 0.001$ above the best
value, with $416$ of the $1000$ bootstrap samples of the adopted fit terminating  on the parameter
bound. We observe no level in the complete odd-parity pool can be moved by more
than $0.74\sigma$ of its own error over the whole allowed range of the
coupling, since the $p^{*7}$ barrier suppresses the wave over the entire
spectrum.  The allowed range translates into $|\delta(\SFh)| < 1.6^\circ$ at
$68\%$ and $< 3.1^\circ$ at $95\%$ at the top of the fitted window, against
$\delta(\SPo) = -66.4^\circ$ there. We quote this bound as our result for $^1F_3$, and no value for $A(\SFh)$.
The five $\SFh$-only levels therefore cannot constrain the fit, they are
kept so that the $F$ wave is tested, not because they resolve it
(Sec.~\ref{sec:results_pf:levels}).  The
$\SPo$ results do not depend on the $F$ wave: switching it off in the
adopted fit moves the $\SPo$ coefficients by under $0.2$ standard
deviations.

\subsubsection{The \texorpdfstring{$\SHf$}{1H5} level and the \texorpdfstring{$L\le3$}{L<=3} truncation}
\label{sec:results_pf:hwave}

Two rest-frame levels, $T_{1u}[4]$ and $T_{2u}[2]$, cannot be described by any $L \leq 3$ model. They lie $4.7 \sigma$ and $3.3 \sigma$ above the $n^2 =5$ non-interacting shell, which contains two levels in each irrep. With $L \leq 3$ the second $T_{1u}$ root stays on the non-interacting shell, since $^1F_3$ is too weak to move it, and $T_{2u}$ has a single root. Both levels are excluded from the $L \leq 3$ fits.

Extending the bases to $L=5$ adds the $\SHf$ wave, which enters the rest-frame spectrum only at this shell. With the $^1 P_1$ and $^1 F_3$ amplitudes held at the adopted fit and one $\SHf$ coefficient, $\Tilde{K}^{-1}(\SHf)/m_N^{11} = \sqrt s A(\SHf)$, the ten rest-frame odd-parity levels constrain the wave with $\chi^2 = 13.4$ with $9$  degrees of freedom 
\begin{equation}
    \delta(\SHf) = (-4.0^{+(0.8)}_{-(0.5)})^{\circ} \quad\text{at}\quad \Ecm/\mN = 2.169
\end{equation}
while without the $H$ wave $T_{1u}[4]$ is $4.9\sigma$ from its root and $T_{2u}[2]$ has none. Switching $^1F_3$ off moves the $T_{1u}[4]$ root by $0.4\sigma$. With this determination, the two levels indicate a repulsive $^1H_5$ phase shift of a few degrees at $p^*\approx m_\pi$. We do not quote this as a determination of the wave, since it relies on two levels at the top of their spectra, with the $P$ and $F$ wave amplitudes not refit, and $L=7$ is further neglected.

%% file: tables/pf_ladder.tex
\begin{tabular}{lrrrr}
$\SPo$ parametrization & $\chi^2$ & dof & $\chidof$ & AIC \\
\colrule
1 term (baseline) & $89.03$ & 27 & $3.30$ & $+35.03$ \\
2 term & $48.16$ & 26 & $1.85$ & $-3.84$ \\
3 term (adopted)$^{\dagger}$ & $24.56$ & 25 & $0.98$ & $-25.44$ \\
4 term & $24.56$ & 24 & $1.02$ & $-23.44$ \\
\end{tabular}

%% file: sections/discussion.tex
\section{Discussion}
\label{sec:discussion}

\subsection{The isosinglet waves at $\mpi = \mK \approx 714$~MeV}
\label{sec:discussion:global}

In summary, $\TSo$ is attractive but unbound, with a virtual
state $7.5$~MeV below threshold; the $\TSo$--$\TDo$ mixing angle is
nonzero; $\TDt$ and $\TDh$ are weak, below $10^\circ$ over the fitted range,
and both attractive; $\SPo$ is repulsive and reaches $-66^\circ$ at the top
of its window; and $\SFh$ is consistent with zero, with $\vert \delta(^1 F_3 ) \vert < 3.1^{\circ}$ at $95\%$.

\begin{figure*}[t]
  \centering
  \includegraphics[width=0.98\textwidth]{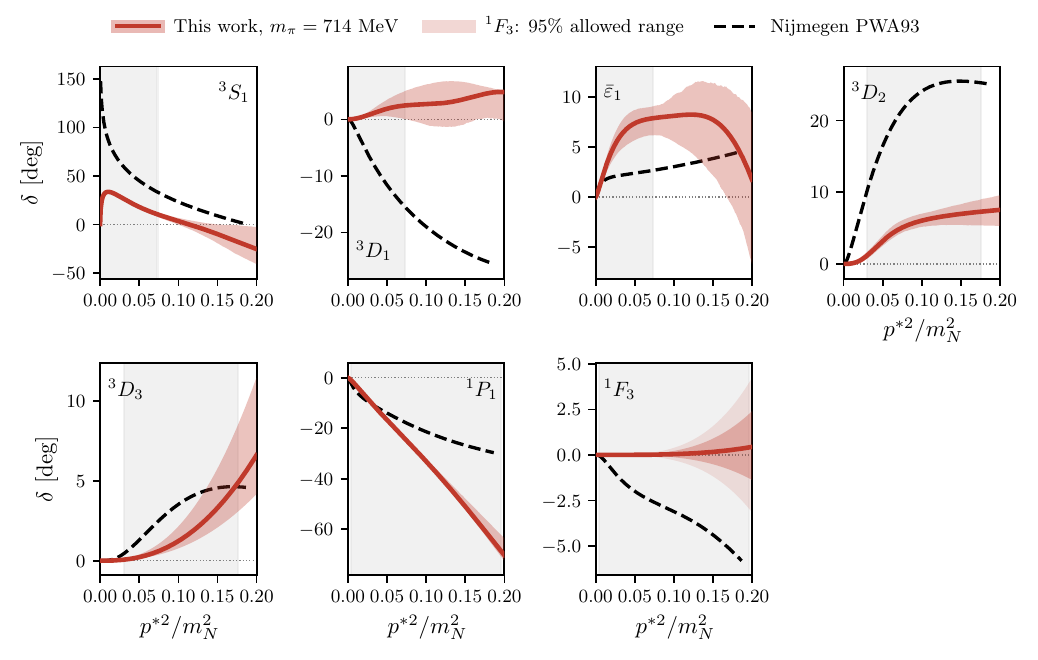}
  \caption{The isosinglet waves of this work against the physical-point
  Nijmegen PWA93 partial-wave analysis~\cite{Stoks:1993tb}.  Nuclear-bar
  (Stapp) phases are plotted against $\psq/\mN^2$, with each calculation in
  units of its own nucleon mass; no sign convention is applied to either
  curve.  The shaded region is the fit window of each sector; outside it the
  curves and bands are the extrapolation of the fitted forms.  Bands are the pointwise
  $68\%$ intervals of the bootstrap samples for the
  adopted fits (Table~\ref{tab:fitsummary}), so they carry the full
  correlation between the coefficients of each wave; the $\TDt$ and $\TDh$
  bands are those of the twelve-level $D$-wave fit.  For $\SFh$ the line is the best fit and the bands are the the ranges allowed at $68\%$ and $95\%$ by the profile of Sec.~\ref{sec:results_pf:central}.}
  \label{fig:nijmegen}
\end{figure*}

Figure~\ref{fig:nijmegen} sets the waves against the Nijmegen PWA93
analysis of physical $NN$ data~\cite{Stoks:1993tb}.  The comparison is qualitative, since the two calculations are at
different quark masses and the choice of momentum variable is itself a
convention.  We plot both against the center-of-momentum $\psq$ in units
of the respective nucleon mass, the fit variable of this work, with the
PWA93 phases placed at $\psq = \mN T_{\rm lab}/2$, which is exact for
equal masses. With this caveat, the figure shows the following.  $\TSo$ is far weaker than at the physical point,
where the bound deuteron drives the phase to $180^\circ$ at threshold;
here it peaks at $34^\circ$.  $\TDt$ has the physical-point sign at about a
third of its size, and $\TDh$ the physical-point sign and, at the top of
the window, a comparable size.  $\TDo$ is small and of the opposite sign to
PWA93, with the lower edge of its band close to zero, and $\epsbar$ has
the physical-point sign and, above $\psq \approx 0.02\,\mN^2$, two to
three times its size.  In the odd-parity sector $\SPo$ is
repulsive in both, but the lattice phase is the larger in magnitude over
the whole window, $-66^\circ$ against $-30^\circ$ at $\psq = 0.19\,\mN^2$, while $^1F_3$ is bounded by $\vert\delta\vert < 3.1^\circ$ at $95\%$ where PWA93 gives $-5.8^\circ$.  The heavy quark mass therefore does not uniformly reduce every wave; the
$S$-wave attraction is reduced, while the $\TSo$--$\TDo$ mixing and the
odd-parity repulsion are enhanced.

\subsection{Comments on the mixing angle}
\label{sec:discussion:tensor}
\label{sec:discussion:signcaveat}

Two conclusions follow from the fits without further modelling.  First,
the $\TSo$--$\TDo$ mixing is present, with $h$ nonzero at $4\sigma$ and a
fit without it worse by $\dchisq = 16.8$.  Second, the inclusion of the mixing angle does not significantly affect the
conclusions regarding the pole structure.  By Eq.~\eqref{eq:polefactorize} the pole condition
depends only on the eigenchannel amplitudes, and the coupling enters the
position of the virtual state only through the refit of $\Ktinv_\alpha$,
which moves it from $-6.2$~MeV without mixing to $-7.5$~MeV with it.  The
absence of a bound state at this quark mass is therefore a property of the
$\alpha$ eigenchannel, i.e.\ of the predominantly $S$-wave attraction.

The magnitude of the mixing is stable across every variation tried, but
its overall sign requires care.  We quote $h$ in the sign convention of
$NN$ phenomenology~\cite{Blatt:1952zz,Stapp:1956mz,Stoks:1993tb}, whose
off-diagonal $\TSo$--$\TDo$ amplitude is opposite in sign to that of
Refs.~\cite{Briceno:2013lba,Briceno:2013bda,Briceno:2014oea}, which the box
matrix of Ref.~\cite{Morningstar:2017spu} follows; the mismatch between the two conventions is discussed in Ref.~\cite{BaryonScattering:2026voj}.  The off-diagonal element
of Eq.~\eqref{eq:bbblock} therefore enters the quantization condition with
its sign reversed.  In this convention the nuclear-bar mixing angle is
positive, with the sign of the physical-point PWA93 value.  Within our fit the sign is not
free: flipping the sign of $h$ raises $\chi^2$ by about $61$, and no
minimum with the opposite sign exists.  The sign information lives
entirely in the moving frames, since the rest-frame $T_{1g}$ determinant is
invariant under $h \to -h$ (at rest the box matrix does not connect
$\ell = 0$ with $\ell = 2$, so $\epsone$ enters the rest-frame $J = 1$ block
only through $\cos 2\epsone$ and $\sin^2 2\epsone$, both even in $\epsone$),
and it therefore rests on the off-diagonal elements of the boosted box
matrix, whose sign depends on the phase conventions of the $|JmLS\rangle$
basis and of the rotation $O(\epsone)$ in Eq.~\eqref{eq:bbblock}.  Because the diagonal
elements of Eq.~\eqref{eq:bbblock} are even in $\epsone$ and the off-diagonal
element is odd, the convention of
Refs.~\cite{Briceno:2013lba,Briceno:2013bda} reports $-h$ with an
identical $\chi^2$ and identical remaining parameters
(Appendix~\ref{app:mixing}), and an independent fit of the same spectra
reports $h = +7.3$. 

\subsection{Comments on systematics}
\label{sec:discussion:syst}

The uncertainties quoted in Sec.~\ref{sec:results} are statistical.  Four further effects should be noted.

\paragraph{Parametrization and level selection.}

Changing the even-parity level selection, with an energy cutoff at
$\Ecm/\mN < 2.06$, dropping the $\Psq = 4$ frame, or taking the spectrum
from an alternative analysis of the same correlators moves $h$ by at most
$1.0$, about half of its statistical error, and dropping the $\sqrt{s}$
prefactor of Eq.~\eqref{eq:kinv_ere} for the $\alpha$ eigenchannel moves it
by $0.01$.  We do not fold
these into the quoted error.

\paragraph{Range of the parametrization.}
One-pion exchange places the nearest left-hand singularity of the
partial-wave amplitude at $\psq = -\mpi^2/4$, so a polynomial
parametrization of $\Ktinv$ such as Eq.~\eqref{eq:kinv_ere} has a radius of
convergence $|\psq| < (\mpi/2)^2 = 0.0484\,\mN^2$.  This limits the
parametrization, not the quantization condition, whose neglected
corrections are of order $e^{-\mpi L}$ with $\mpi L \approx 14.8$, and
whose left-hand cut begins at $\psq = -\mpi^2/4$~\cite{Bubna:2024izx}. In the even-parity
sector, $3$ of the $33$ levels lie beyond the radius; refitting without them
moves $h$ by less than $0.1$ and the $\alpha$ coefficients by a few percent
of their statistical errors, and
the virtual state of Sec.~\ref{sec:results_sd:pole} sits at $9\%$ of the
radius.  In the odd-parity sector $17$ of the $29$ levels lie outside it,
by up to a factor of $3.9$, requiring three coefficients, and
the coefficients parametrize the amplitude over the window rather than
being the leading terms of a convergent effective-range expansion.

\paragraph{Reconstruction of the center-of-momentum energy.}
$\Ecm$ is rebuilt from the measured interaction energy with the continuum
single-nucleon dispersion relation (Sec.~\ref{sec:QC}), as in
Ref.~\cite{BaryonScattering:2025ziz}. The single-nucleon energies on this ensemble deviate from the continuum dispersion relation, with Ref.~\cite{BaryonScattering:2025ziz} finding $E_n^2 = m_N^2 + \xi n (2\pi/L)^2$ with $\xi = 0.9790(53)$. Using the measured single-nucleon energies
instead leaves $\chidof$ nearly unchanged but moves $h$ from $+7.6$ to
$+16.3$, so at a single lattice spacing this is the largest systematic on
$h$.  The two reconstructions must agree as $a \to 0$, and discretization
effects in the quantization condition have recently been analyzed in
Ref.~\cite{Hansen:2024cai}, which
supports the continuum reconstruction used here as the better approach.

\paragraph{Truncations and the mixing ansatz.}
The quantization condition is truncated at $L \le 2$ (even parity) and
$L \le 3$ (odd parity), with the two rest-frame levels that require  $L = 5$ identified and excluded (Sec.~\ref{sec:results_pf:hwave}).  The mixing angle is linear in
$\psq$, Eq.~\eqref{eq:thetalinear}, while a $p^{*4}$ term is not supported but not
excluded, and the two forms differ in the upper half of the window
(Sec.~\ref{sec:results_sd:mixing}). 

\paragraph{Summary.}
All results are at a single lattice spacing and a single volume.  The
variations tried, of level selection, parametrization, mixing ansatz and
$D$-wave treatment, do not produce large changes, moving $h$ by at most
about half of its statistical error, while the reconstruction of $\Ecm$ is
the one effect that requires a second lattice spacing.

%% file: sections/conclusions.tex
\section{Conclusions and outlook}
\label{sec:conclusions}

We have determined the isosinglet two-nucleon partial waves beyond the
$S$ wave at the SU(3) flavor-symmetric point, $\mpi = \mK \approx 714$~MeV,
from the finite-volume spectra of Ref.~\cite{BaryonScattering:2025ziz}, fitting
each sector with one family of $K$-matrix parametrizations,
Eq.~\eqref{eq:kinv_ere}, with the number of coefficients per wave chosen by
the Akaike information
criterion among the parametrizations free of spurious poles.

The $\TSo$--$\TDo$ mixing angle is resolved.  The Blatt--Biedenharn slope
is $h = 7.6\,(1.8)$, a fit without mixing is worse by $\dchisq = 16.8$ on
$33$ levels, and the joint fit of all four even-parity waves to $45$ levels gives
$h = 7.4\,(1.7)$.  A nonzero
$\TSo$--$\TDo$ mixing has also been reported at an SU(3) point with
$\mpi \approx 420$~MeV~\cite{Green:2022rjj}.  Its sign is quoted in the convention of $NN$
phenomenology, in which the nuclear-bar mixing angle has the sign of the
physical-point value (Sec.~\ref{sec:discussion:signcaveat}). The $\TSo$
channel is attractive but unbound, with a virtual state at
$\Ecm - 2\mN = -7.5\,^{+1.6}_{-2.2}$~MeV and none of $1000$ bootstrap
samples binding; the mixing angle drops out of the pole condition and
shifts the virtual state by about $1$~MeV through the refit.  The $D$ waves
are weak, below $10^\circ$ over the fitted range, with $\TDt$ and $\TDh$
both attractive.  $\SPo$ is repulsive, reaching
$\delta = (-66.4^{+6.0}_{-2.1})^\circ$ at the top of its window, while the
$\SFh$ wave, fitted alongside it, is consistent with zero, with $\vert \delta (^1F_3)\vert < 3.1^\circ$ at $95\%$ at the top of the energy window.

The largest source of systematic uncertainty is that all results are at a
single lattice spacing.  The continuum dispersion relation used to
reconstruct the center-of-momentum energy is motivated by
Ref.~\cite{Hansen:2024cai}, but residual
discretization effects are not excluded, and the factor of two in $h$
between the two reconstructions (Sec.~\ref{sec:discussion:syst}) indicates
their possible size, and a second lattice spacing is the direct way to
control them. The same
analysis along the CLS trajectory toward lighter pion masses would give
the quark-mass dependence needed to match to effective field theory, and
the isotriplet tower beyond $\SSo$ is accessible on the same spectra.

This work demonstrates how lattice QCD calculations can constrain
interactions in higher partial waves and opens the door for studies at
lower quark masses.
\vspace{0.2in}

DATA AVAILABILITY: 
The main data sets including the correlation matrices and extracted energies are available at NERSC via \url{https://portal.nersc.gov/cfs/m2986/cosmon/cls/nn_c103_hpw/}.  The analysis
software used to generate the results presented in this
work can be found at the git repo: \url{https://github.com/cosmon-collaboration/nn_c103_analysis/}.

%% file: sections/appendix.tex
\section{Irrep decompositions and frozen level tables}
\label{app:irreps}

Table~\ref{tab:irreps} gives the subset of the irrep-to-partial-wave map
used in the fits.  The complete decomposition for both parities and both
isospin channels, generated from the finite-volume analysis of
Refs.~\cite{Briceno:2013lba,Briceno:2013bda}, is reproduced here together
with the frozen level tables --- frame, irrep, level index, and dominant
wave content --- that define the data for every fit in this paper.

\begin{table}[t]
  \centering
  \caption{Complete irrep-to-partial-wave map for the isosinglet channel,
  truncated at $L \le 3$, in the lattice little-group labels used by the
  spectrum files.  Multiplicities count the number of embeddings of a
  $(J,L,S)$ block in the irrep.  Irreps containing no $I=0$ wave below the
  truncation are omitted.  The map follows
  Refs.~\cite{Briceno:2013lba,Briceno:2013bda} with the
  \textsc{BMat}~\cite{Morningstar:2017spu} label conventions; odd parity
  swaps $A_1 \leftrightarrow A_2$ (and $B_1 \leftrightarrow B_2$ in
  $C_{4v}$) relative to the chiral-group labels of the former, because the
  mirror operations are $\sigma = C_2 \times P$.}
  \label{tab:irrepfull}
  \begin{ruledtabular}
  \input{tables/irrep_map}
  \end{ruledtabular}
\end{table}

The frozen level tables that define the data for each fit are given in
Appendix~\ref{app:fits:levels}.

\section{Mixing-angle conventions}
\label{app:mixing}

The coupled $J^P = 1^+$ block is parametrized in the Blatt--Biedenharn
(eigenphase) basis, Eq.~\eqref{eq:bbblock}, in which the fitted quantities
are the two eigenphases $\delta_{1\alpha}$, $\delta_{1\beta}$ and the
rotation angle $\epsone$.  Phenomenological analyses use the
Stapp, or nuclear-bar, convention, related by Eqs.~\eqref{eq:sumrule} and
\eqref{eq:mixconv}.  We convert per bootstrap draw, and only bar-converted
curves are labelled $\TSo$ and $\TDo$; the raw fit output is a pair of
eigenphases, which are not the $S$- and $D$-wave phase shifts.  The
conversion was validated against direct reconstruction of the $S$ matrix at
the level of $10^{-12}$, and reproduces the conversion between the PWA93
eigenphases and nuclear-bar phases~\cite{Stoks:1993tb} to $10^{-5}$ degrees.
Below the inelastic threshold the coupled $S$ matrix is unitary and
symmetric, and the two parametrizations are
\begin{equation}
  S = O(\epsone)
      \begin{pmatrix} e^{2i\delta_{1\alpha}} & 0 \\ 0 & e^{2i\delta_{1\beta}} \end{pmatrix}
      O(\epsone)^{\top}
  \label{eq:sbb}
\end{equation}
in the Blatt--Biedenharn convention, with $O$ the same rotation as in
Eq.~\eqref{eq:bbblock}, and
\begin{equation}
  S = \begin{pmatrix}
        \cos 2\epsbar\, e^{2i\bar\delta_S} &
        i \sin 2\epsbar\, e^{i(\bar\delta_S + \bar\delta_D)} \\
        i \sin 2\epsbar\, e^{i(\bar\delta_S + \bar\delta_D)} &
        \cos 2\epsbar\, e^{2i\bar\delta_D}
      \end{pmatrix}
  \label{eq:sbar}
\end{equation}
in the Stapp convention.  The sign of $\epsone$ is that of the
phenomenological analyses in which Eqs.~\eqref{eq:sbb} and \eqref{eq:sbar}
are defined, and the off-diagonal $K$-matrix element passed to the box
matrix, which follows Refs.~\cite{Briceno:2013lba,Briceno:2013bda}, carries
the opposite sign (Sec.~\ref{sec:discussion:signcaveat}).

Writing $\Sigma = \delta_{1\alpha} + \delta_{1\beta}$ and
$\Delta = \delta_{1\alpha} - \delta_{1\beta}$, Eq.~\eqref{eq:sbb} expands to
\begin{align}
  S_{11} &= e^{i\Sigma}\left(\cos\Delta + i\cos 2\epsone \sin\Delta\right) ,
  \\
  S_{12} &= i\, e^{i\Sigma} \sin 2\epsone \sin\Delta .
\end{align}
Both $S_{12}$ expressions are proportional to $i$ times the exponential of
the phase sum, so matching them gives Eqs.~\eqref{eq:sumrule} and
\eqref{eq:mixconv} at once.  Matching $S_{11}$ against
$\cos 2\epsbar\, e^{i\Sigma} e^{i\bar\Delta}$ with
$\bar\Delta = \bar\delta_S - \bar\delta_D$ and separating real and
imaginary parts gives
\begin{equation}
  \cos 2\epsbar \cos\bar\Delta = \cos\Delta , \qquad
  \cos 2\epsbar \sin\bar\Delta = \cos 2\epsone \sin\Delta ,
  \label{eq:bardiag}
\end{equation}
whose ratio is the branch-friendly form
$\tan\bar\Delta = \cos 2\epsone \tan\Delta$, valid while
$|\epsbar| < 45^\circ$.  Dividing the second of Eqs.~\eqref{eq:bardiag} by
$\sin 2\epsbar$ recovers the third Stapp relation,
$\sin(\bar\delta_S - \bar\delta_D) = \tan 2\epsbar / \tan 2\epsone$.

In the decoupling limit $\epsone \to 0$, one has $\epsbar \to 0$ and
$\bar\Delta \to \Delta$, so the bar phases reduce to the eigenphases.  To
leading order in small $\epsone$,
$\epsbar \simeq \epsone \sin(\delta_{1\alpha} - \delta_{1\beta})$, and the
diagonal phases differ from the eigenphases only at
$\mathcal{O}(\epsone^2)$ --- which is why $\bar\delta_D$ can come out
slightly positive where $\delta_{1\beta}$ is negative.

Both representations are invariant under shifting either diagonal phase by
$180^\circ$, so a definite curve requires a branch policy.  We make the
eigenphases continuous and anchor them to zero at threshold before
converting, convert per bootstrap draw, and check the result against a
direct reconstruction of Eq.~\eqref{eq:sbb}; the two agree to
$10^{-12}$.

Two properties of the conversion cause recurring confusion.  The sum of the two phase shifts is
convention-independent at every energy, Eq.~\eqref{eq:sumrule}.  And the
bar mixing angle is kinematically suppressed relative to the
Blatt--Biedenharn one whenever the eigenphases approach each other,
Eq.~\eqref{eq:mixconv}, in our fit $\epsone$ runs to $\approx 33^\circ$
while $\epsbar$ saturates near $8^\circ$.  Neither is ``the'' mixing angle: they are the same physics in two
parametrizations, and must be compared within a convention.  

Finally, the diagonal elements of Eq.~\eqref{eq:bbblock} are even in
$\epsone$ and the off-diagonal element is odd, so the opposite rotation
handedness reports $-h$ with an identical $\chi^2$ and identical
remaining parameters.  This is the algebraic origin of the convention
dependence of the sign discussed in Sec.~\ref{sec:discussion:signcaveat}.

\begin{figure}[t]
\includegraphics[width=\columnwidth]{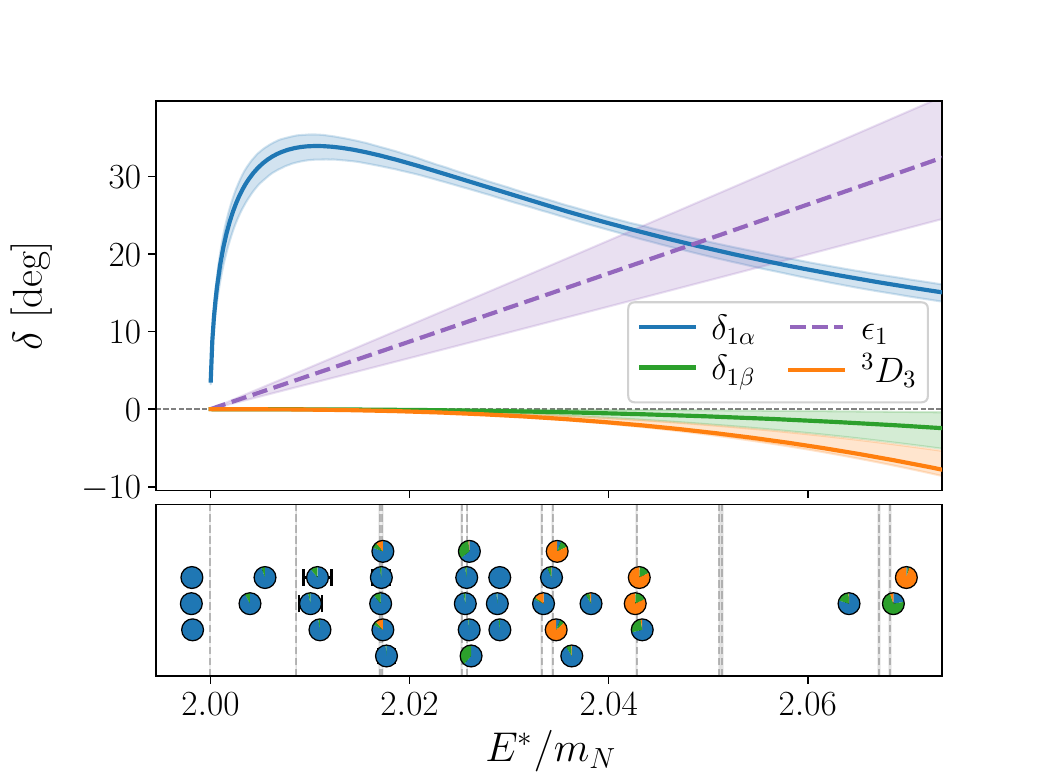}
\caption{\label{fig:bbvsbar}
The adopted $33$-level fit in the Blatt--Biedenharn convention: the eigenphases $\delta_{1\alpha}$, $\delta_{1\beta}$ and the mixing angle $\epsone$ as fitted, with the uncoupled $\TDh$.  Bands are pointwise $68\%$ intervals from the $N_{\rm bs} = 1000$ bootstrap.  Compare Fig.~\ref{fig:sdphases}, which shows the same fit converted to the Stapp convention.}
\end{figure}

\section{Fit-quality details}
\label{app:fits}

\subsection{Frozen level tables}
\label{app:fits:levels}

Tables~\ref{tab:levg2} and \ref{tab:levpf} list the level selections that
define the data for the two coupled-sector fits, and Table~\ref{tab:levd23}
the twelve-level $D$-wave selection, together with the measured
energies, the fit observable, the best-fit values, and the corresponding
single-wave L\"uscher point, so that every number entering the two central
$\chi^2$ can be read off directly.  Level indices are zero-based within
each frame/irrep spectrum and refer to the ordering of the measured
energies.  The compact-error notation $2.00397(50)$ means
$2.00397 \pm 0.00050$. 

One entry needs care.  The last column
is obtained by inverting the quantization condition at the measured $\Ecm$
for the leading wave alone, which is the map that generates the points of a
$\kcot{}$-versus-\psq\ plot.  That map is the
L\"uscher zeta function and it has a pole at every non-interacting energy,
so a level lying close to such a wall has a bootstrap cloud that is
strongly asymmetric or that straddles the pole entirely.  Errors are
therefore quoted as $16/84$ percentiles rather than as a symmetric
deviation, and the levels whose cloud spans a pole are marked $\dagger$
rather than assigned a number: for those the single-wave inversion carries
no usable information, even though the level itself constrains the fit
normally through the quantization condition.  Sixteen of the $33$
even-parity levels and three of the $29$ odd-parity levels fall in this
class.

\begin{table*}[t]
  \centering
  \caption{The $33$-level even-parity selection with the
  measured centre-of-mass energy, the fit observable \psq, the best-fit
  value, the diagonal residual, and the single-wave \TSo\ L\"uscher point.
  Best-fit values and residuals are those of the adopted fit of
  Sec.~\ref{sec:results_sd:sector}, i.e.\ Eq.~\eqref{eq:kinv_ere} for every
  wave.  $\dagger$ marks levels whose bootstrap cloud straddles a zeta pole,
  where the single-wave inversion is not meaningful (see text).}
  \label{tab:levg2}
  \begin{ruledtabular}
  \input{tables/leveldata_g2}
  \end{ruledtabular}
\end{table*}

\begin{table*}[t]
  \centering
  \caption{The adopted $29$-level odd-parity selection, columns as
  in Table~\ref{tab:levg2} with the single-wave point now referred to \SPo.
  No level exceeds $2.6\sigma$.}
  \label{tab:levpf}
  \begin{ruledtabular}
  \input{tables/leveldata_r7}
  \end{ruledtabular}
\end{table*}

\begin{table}[t]
  \centering
  \caption{The twelve-level $D$-wave selection: the irrep each
  level comes from and the $D$ waves that irrep subduces, the measured
  centre-of-mass energy, and the corresponding root of the adopted fit.  All
  twelve are rest-frame levels.  $\chi^2$ is computed on \psq\ with the full
  bootstrap covariance between levels.}
  \label{tab:levd23}
  \begin{ruledtabular}
  \input{tables/leveldata_d23}
  \end{ruledtabular}
\end{table}

%% file: tables/irrep_map.tex
\begin{tabular}{llll}
$\Psq$ & group & irrep & content \\
\colrule
\multicolumn{4}{c}{\textit{even parity ($S=1$)}} \\
$0$ & $O_h$ & $A2g$ & $\TDh$ \\
 & & $Eg$ & $\TDt$ \\
 & & $T1g$ & ($\TSo$--$\TDo$) $\oplus$ $\TDh$ \\
 & & $T2g$ & $\TDt$ $\oplus$ $\TDh$ \\
$1$ & $C_{4v}$ & $A1$ & $\TDt$ \\
 & & $A2$ & ($\TSo$--$\TDo$) $\oplus$ $\TDh$ \\
 & & $B1$ & $\TDt$ $\oplus$ $\TDh$ \\
 & & $B2$ & $\TDt$ $\oplus$ $\TDh$ \\
 & & $E$ & ($\TSo$--$\TDo$) $\oplus$ $\TDt$ $\oplus$ $2\,\TDh$ \\
$2$ & $C_{2v}$ & $A1$ & $2\,\TDt$ $\oplus$ $\TDh$ \\
 & & $A2$ & ($\TSo$--$\TDo$) $\oplus$ $\TDt$ $\oplus$ $2\,\TDh$ \\
 & & $B1$ & ($\TSo$--$\TDo$) $\oplus$ $\TDt$ $\oplus$ $2\,\TDh$ \\
 & & $B2$ & ($\TSo$--$\TDo$) $\oplus$ $\TDt$ $\oplus$ $2\,\TDh$ \\
$3$ & $C_{3v}$ & $A1$ & $\TDt$ $\oplus$ $\TDh$ \\
 & & $A2$ & ($\TSo$--$\TDo$) $\oplus$ $2\,\TDh$ \\
 & & $E$ & ($\TSo$--$\TDo$) $\oplus$ $2\,\TDt$ $\oplus$ $2\,\TDh$ \\
$4$ & $C_{4v}$ & \multicolumn{2}{l}{as $\Psq = 1$} \\
\colrule
\multicolumn{4}{c}{\textit{odd parity ($S=0$)}} \\
$0$ & $O_h$ & $A2u$ & $\SFh$ \\
 & & $T1u$ & $\SPo$ $\oplus$ $\SFh$ \\
 & & $T2u$ & $\SFh$ \\
$1$ & $C_{4v}$ & $A1$ & $\SPo$ $\oplus$ $\SFh$ \\
 & & $B1$ & $\SFh$ \\
 & & $B2$ & $\SFh$ \\
 & & $E$ & $\SPo$ $\oplus$ $2\,\SFh$ \\
$2$ & $C_{2v}$ & $A1$ & $\SPo$ $\oplus$ $2\,\SFh$ \\
 & & $A2$ & $\SFh$ \\
 & & $B1$ & $\SPo$ $\oplus$ $2\,\SFh$ \\
 & & $B2$ & $\SPo$ $\oplus$ $2\,\SFh$ \\
$3$ & $C_{3v}$ & $A1$ & $\SPo$ $\oplus$ $2\,\SFh$ \\
 & & $A2$ & $\SFh$ \\
 & & $E$ & $\SPo$ $\oplus$ $2\,\SFh$ \\
$4$ & $C_{4v}$ & \multicolumn{2}{l}{as $\Psq = 1$} \\
\end{tabular}

%% file: tables/leveldata_g2.tex
\begin{tabular}{c l c c c c c}
$\Psq$ & irrep & $n$ & $\Ecm/\mN$ & $\psq/\mN^2$ & $\psq_{\rm fit}/\mN^2$ & $\kcot{\TSo}/\mN$ \\
\colrule
$0$ & $T_{1g}$ & $0$ & $1.99808(23)$ & $-0.00192(23)$ & $-0.00193$ & $ 0.078^{+0.022}_{-0.018} $ \\
 &  & $1$ & $2.02882(34)$ & $0.02903(34)$ & $0.02931$ & $ 0.302^{+0.027}_{-0.018} $ \\
 &  & $2$ & $2.03483(30)$ & $0.03514(30)$ & $0.03499$ & \multicolumn{1}{c}{$\dagger$} \\
 &  & $3$ & $2.06414(30)$ & $0.06517(31)$ & $0.06514$ & $ 0.850^{+0.065}_{-0.066} $ \\
 &  & $4$ & $2.06860(42)$ & $0.06978(44)$ & $0.06976$ & \multicolumn{1}{c}{$\dagger$} \\
 &  & $5$ & $2.06990(31)$ & $0.07112(32)$ & $0.07112$ & $ -2.329^{+0.267}_{-0.698} $ \\
\colrule
$1$ & $A_{2}$ & $0$ & $2.00397(50)$ & $0.00398(50)$ & $0.00471$ & $ 0.059^{+0.024}_{-0.009} $ \\
 &  & $1$ & $2.03823(45)$ & $0.03860(45)$ & $0.03898$ & $ 0.505^{+0.064}_{-0.043} $ \\
 &  & $2$ & $2.04337(23)$ & $0.04384(24)$ & $0.04372$ & \multicolumn{1}{c}{$\dagger$} \\
\colrule
$1$ & $E$ & $0$ & $2.00548(28)$ & $0.00549(28)$ & $0.00548$ & $ 0.134^{+0.014}_{-0.021} $ \\
 &  & $1$ & $2.03630(54)$ & $0.03663(55)$ & $0.03726$ & $ 0.331^{+0.047}_{-0.026} $ \\
 &  & $2$ & $2.04267(62)$ & $0.04313(63)$ & $0.04343$ & \multicolumn{1}{c}{$\dagger$} \\
 &  & $3$ & $2.04308(49)$ & $0.04354(50)$ & $0.04383$ & \multicolumn{1}{c}{$\dagger$} \\
\colrule
$2$ & $A_{2}$ & $0$ & $2.0101(12)$ & $0.0101(12)$ & $0.01128$ & $ 0.100^{+0.039}_{-0.018} $ \\
 &  & $1$ & $2.01732(15)$ & $0.01739(15)$ & $0.01730$ & \multicolumn{1}{c}{$\dagger$} \\
\colrule
$2$ & $B_{1}$ & $0$ & $2.01100(35)$ & $0.01103(36)$ & $0.01134$ & $ 0.133^{+0.017}_{-0.011} $ \\
 &  & $1$ & $2.01732(34)$ & $0.01740(34)$ & $0.01722$ & \multicolumn{1}{c}{$\dagger$} \\
\colrule
$2$ & $B_{2}$ & $0$ & $2.0108(14)$ & $0.0108(14)$ & $0.01249$ & $ 0.123^{+0.073}_{-0.030} $ \\
 &  & $1$ & $2.01710(32)$ & $0.01717(33)$ & $0.01722$ & \multicolumn{1}{c}{$\dagger$} \\
\colrule
$3$ & $A_{2}$ & $0$ & $2.01768(79)$ & $0.01776(80)$ & $0.01733$ & $ 0.221^{+0.024}_{-0.032} $ \\
 &  & $1$ & $2.02599(28)$ & $0.02616(29)$ & $0.02608$ & \multicolumn{1}{c}{$\dagger$} \\
 &  & $2$ & $2.02618(40)$ & $0.02635(40)$ & $0.02574$ & \multicolumn{1}{c}{$\dagger$} \\
\colrule
$3$ & $E$ & $0$ & $2.01717(89)$ & $0.01724(90)$ & $0.01742$ & $ 0.200^{+0.024}_{-0.020} $ \\
 &  & $1$ & $2.02560(31)$ & $0.02577(31)$ & $0.02598$ & \multicolumn{1}{c}{$\dagger$} \\
 &  & $2$ & $2.02574(25)$ & $0.02591(25)$ & $0.02611$ & \multicolumn{1}{c}{$\dagger$} \\
 &  & $3$ & $2.02601(31)$ & $0.02618(31)$ & $0.02555$ & \multicolumn{1}{c}{$\dagger$} \\
\colrule
$4$ & $A_{2}$ & $0$ & $1.99821(20)$ & $-0.00179(20)$ & $-0.00190$ & $ 0.088^{+0.021}_{-0.020} $ \\
 &  & $1$ & $2.02906(41)$ & $0.02927(42)$ & $0.02864$ & $ 0.346^{+0.024}_{-0.034} $ \\
 &  & $2$ & $2.03426(28)$ & $0.03455(28)$ & $0.03457$ & \multicolumn{1}{c}{$\dagger$} \\
\colrule
$4$ & $E$ & $0$ & $1.99814(18)$ & $-0.00186(18)$ & $-0.00190$ & $ 0.081^{+0.019}_{-0.015} $ \\
 &  & $1$ & $2.02907(33)$ & $0.02929(33)$ & $0.02905$ & $ 0.347^{+0.030}_{-0.021} $ \\
 &  & $2$ & $2.03346(33)$ & $0.03374(34)$ & $0.03397$ & \multicolumn{1}{c}{$\dagger$} \\
 &  & $3$ & $2.03473(29)$ & $0.03503(30)$ & $0.03491$ & \multicolumn{1}{c}{$\dagger$} \\
\end{tabular}

%% file: tables/leveldata_r7.tex
\begin{tabular}{c l c c c c c}
$\Psq$ & irrep & $n$ & $\Ecm/\mN$ & $\psq/\mN^2$ & $\psq_{\rm fit}/\mN^2$ & $p^{*3}\cot\delta_{\SPo}/\mN^{3}$ \\
\colrule
$0$ & $A_{2u}$ & $0$ & $2.10283(59)$ & $0.10547(62)$ & $0.10420$ & $ -0.009^{+0.002}_{-0.008} $ \\
\colrule
$0$ & $T_{1u}$ & $0$ & $2.03667(23)$ & $0.03701(23)$ & $0.03694$ & $ -0.031^{+0.002}_{-0.004} $ \\
 &  & $1$ & $2.07473(33)$ & $0.07612(34)$ & $0.07609$ & $ -0.044^{+0.002}_{-0.003} $ \\
 &  & $2$ & $2.10727(34)$ & $0.11014(36)$ & $0.11010$ & $ -0.049^{+0.002}_{-0.004} $ \\
 &  & $3$ & $2.13847(49)$ & $0.14326(53)$ & $0.14294$ & $ -0.041^{+0.006}_{-0.012} $ \\
 &  & $5$ & $2.18164(85)$ & $0.18989(93)$ & $0.18891$ & $ -0.025^{+0.004}_{-0.013} $ \\
\colrule
$0$ & $T_{2u}$ & $0$ & $2.06877(31)$ & $0.06995(32)$ & $0.06943$ & $ -0.005^{+0.002}_{-0.008} $ \\
 &  & $1$ & $2.16676(77)$ & $0.17371(83)$ & $0.17392$ & \multicolumn{1}{c}{$\dagger$} \\
\colrule
$1$ & $A_{1}$ & $0$ & $2.00965(21)$ & $0.00968(22)$ & $0.00956$ & $ -0.018^{+0.001}_{-0.006} $ \\
 &  & $2$ & $2.04548(33)$ & $0.04600(34)$ & $0.04534$ & $ -0.027^{+0.001}_{-0.006} $ \\
 &  & $5$ & $2.08038(50)$ & $0.08200(52)$ & $0.08211$ & $ -0.047^{+0.005}_{-0.008} $ \\
\colrule
$1$ & $B_{1}$ & $0$ & $2.04283(17)$ & $0.04328(17)$ & $0.04331$ & $ 0.028^{+0.000}_{-0.038} $ \\
 &  & $4$ & $2.10926(33)$ & $0.11225(35)$ & $0.11223$ & \multicolumn{1}{c}{$\dagger$} \\
\colrule
$1$ & $E$ & $4$ & $2.04681(26)$ & $0.04736(27)$ & $0.04735$ & $ -0.036^{+0.001}_{-0.003} $ \\
 &  & $9$ & $2.08323(31)$ & $0.08497(32)$ & $0.08477$ & $ -0.045^{+0.001}_{-0.003} $ \\
 &  & $13$ & $2.11175(32)$ & $0.11487(33)$ & $0.11480$ & $ -0.047^{+0.004}_{-0.010} $ \\
\colrule
$2$ & $A_{1}$ & $0$ & $2.01866(24)$ & $0.01875(24)$ & $0.01863$ & $ -0.023^{+0.001}_{-0.005} $ \\
 &  & $3$ & $2.05358(60)$ & $0.05430(62)$ & $0.05356$ & $ -0.027^{+0.005}_{-0.010} $ \\
 &  & $7$ & $2.09008(35)$ & $0.09211(37)$ & $0.09224$ & $ -0.049^{+0.003}_{-0.004} $ \\
\colrule
$2$ & $B_{1}$ & $6$ & $2.05930(44)$ & $0.06018(46)$ & $0.06007$ & $ -0.040^{+0.002}_{-0.002} $ \\
\colrule
$2$ & $B_{2}$ & $2$ & $2.01899(22)$ & $0.01908(22)$ & $0.01894$ & $ -0.023^{+0.002}_{-0.003} $ \\
 &  & $7$ & $2.05326(25)$ & $0.05397(25)$ & $0.05386$ & $ -0.036^{+0.003}_{-0.007} $ \\
 &  & $11$ & $2.09060(32)$ & $0.09265(34)$ & $0.09280$ & $ -0.049^{+0.002}_{-0.004} $ \\
\colrule
$3$ & $A_{1}$ & $0$ & $2.02544(69)$ & $0.02561(69)$ & $0.02579$ & \multicolumn{1}{c}{$\dagger$} \\
 &  & $2$ & $2.02845(40)$ & $0.02865(41)$ & $0.02826$ & $ -0.026^{+0.002}_{-0.003} $ \\
\colrule
$3$ & $E$ & $4$ & $2.02835(51)$ & $0.02855(52)$ & $0.02872$ & $ -0.030^{+0.003}_{-0.006} $ \\
\colrule
$4$ & $A_{1}$ & $0$ & $2.03569(35)$ & $0.03600(35)$ & $0.03575$ & $ -0.029^{+0.003}_{-0.005} $ \\
\colrule
$4$ & $E$ & $4$ & $2.03689(19)$ & $0.03723(20)$ & $0.03690$ & $ -0.028^{+0.001}_{-0.003} $ \\
 &  & $11$ & $2.07504(35)$ & $0.07645(36)$ & $0.07550$ & $ -0.039^{+0.001}_{-0.003} $ \\
\end{tabular}

%% file: tables/leveldata_d23.tex
\begin{tabular}{l l c c c c}
irrep & subduces & $n$ & carried by & $\Ecm/\mN$ & $\Ecm_{\rm fit}/\mN$ \\
\colrule
$E_{g}$ & $\TDt$ & $0$ & $\TDt$ & $2.06677(28)$ & $2.066755$ \\
 &  & $1$ & $\TDt$ & $2.10058(38)$ & $2.100211$ \\
 &  & $2$ & $\TDt$ & $2.16475(95)$ & $2.164727$ \\
\colrule
$A_{2g}$ & $\TDh$ & $0$ & $\TDh$ & $2.06954(57)$ & $2.068088$ \\
 &  & $1$ & $\TDh$ & $2.10158(31)$ & $2.101237$ \\
\colrule
$T_{2g}$ & $\TDt, \TDh$ & $0$ & shared & $2.03416(32)$ & $2.033920$ \\
 &  & $1$ & $\TDt$ & $2.06706(28)$ & $2.067263$ \\
 &  & $2$ & $\TDh$ & $2.06781(29)$ & $2.068130$ \\
 &  & $3$ & shared & $2.10134(53)$ & $2.100885$ \\
 &  & $4$ & shared & $2.13414(53)$ & $2.133071$ \\
 &  & $5$ & $\TDt$ & $2.16340(49)$ & $2.163979$ \\
 &  & $6$ & $\TDh$ & $2.16485(55)$ & $2.165322$ \\
\end{tabular}